\documentclass[final,3p,11pt]{elsarticle}
\usepackage{geometry}
\usepackage{graphicx}
\usepackage{amsmath}
\usepackage{xcolor}
\usepackage{amsthm}
\usepackage{amssymb}
\usepackage{amsfonts}
\usepackage{lineno}
\usepackage{bm}
\usepackage{hyperref}
\usepackage{multirow}
\usepackage{subcaption}
\usepackage{enumitem}
\usepackage{comment}
\usepackage{threeparttable}
\usepackage{todonotes}
\usepackage{booktabs}
\usepackage{tabularx}
\usepackage{float}
\usepackage{tikz}
\usepackage{algorithm}
\usepackage{algpseudocode}
\usetikzlibrary{shapes.geometric, arrows.meta, positioning}

\usepackage{fontawesome5}
\makeatletter
\renewcommand\theaffn{\ensuremath{\ifnum\value{affn}=1\star\else\dagger\fi}}

\makeatletter
\def\ps@pprintTitle{%
  \let\@oddhead\@empty
  \let\@evenhead\@empty
  \let\@oddfoot\@empty
  \let\@evenfoot\@oddfoot
}
\makeatother

\begin{document}

\begin{frontmatter}

\title{\textbf{From Observed Trade-Offs to Learned Behavior in Autonomous Driving}}
\author[add1]{Mohammad Elayan}
\author[add2]{Yongju Kim}
\author[add2]{Soyoung Ahn}
\author[add1]{Wissam Kontar\corref{cor1}}
\address[add1]{Civil \& Environmental Engineering, University of Nebraska–Lincoln}
\address[add2]{Civil \& Environmental Engineering, University of Wisconsin-Madison}
\cortext[cor1]{Corresponding author: wkontar2@nebraska.edu}

\begin{abstract}

Autonomous vehicles (AVs) in mixed traffic face a fundamental tension: risk, flow, and smoothness compete at every timestep, and the right balance depends on context. Most control approaches collapse this tension into a single scalar objective shaped by engineering judgment. This paper takes a different path. We extract behavioral trade-offs from naturalistic AV trajectory data, formalize them as an empirical Pareto surface, and let a reinforcement learning agent discover how to navigate them. Six metrics spanning three behavioral alignment dimensions are reformulated for real-time computation from kinematic observables alone. A reinforcement learning agent then learns to modulate car-following behavior within a behaviorally heterogeneous AV population, guided not by prescribed targets but by what real vehicles have demonstrated is achievable. The resulting policy improved all three dimensions and reduced both individual and co-occurring violations. When deployed without retraining on five unseen scenarios spanning the Highway Capacity Manual facility hierarchy, it adapted its strategy to each context, producing behaviors that were neither programmed nor encountered during training but emerged from a reward signal grounded in observed driving.

\emph{The full pipeline, from trajectory processing to trained policy, is released as an open-source toolkit on \textcolor{blue}{\href{https://github.com/mselayan/morl-sac-av-alignment}{GitHub}}}. 

\end{abstract}

\begin{keyword}
Behavioral Alignment \sep Automated Vehicles \sep Mixed Traffic \sep Pareto Frontiers \sep Reinforcement Learning
\end{keyword}
\end{frontmatter}

\section{Introduction}

Autonomous vehicles (AVs) operating in mixed traffic must continuously balance competing behavioral objectives. Maintaining safe spacing reduces collision risk but can impede traffic flow. Following closely can improve throughput but may amplify disturbance propagation. No single parameter setting resolves all of these tensions simultaneously, and the appropriate balance depends on the traffic context. This multi-objective nature of driving is well recognized in the literature, yet many approaches to AV control optimize a single scalar reward that implicitly encodes a designer's assumptions about how these trade-offs should be resolved~\citep{bensassi2025,czechowski2025}. When the operational context changes or objective priorities shift, the reward may require manual revision.

A growing body of work has examined AV behavior from a multi-objective perspective. Empirical studies have documented significant heterogeneity in car-following dynamics across AV platforms, engine modes, and speed ranges~\citep{ZHONG2024104667,kontar2021multi}. This variability motivates examining the behavioral trade-offs demonstrated in naturalistic data and whether they can guide learning. A gap remains between observing how vehicles navigate these trade-offs and using those observations to improve how they drive. Evaluation does not necessarily feed back into control, while control objectives need not reflect empirically demonstrated trade-offs. This paper connects the two by using the trade-off structure derived from naturalistic data as a learning target.

Closing this loop calls for departures from current practice. First, deriving the trade-off structure from observed behavior rather than analytical assumptions ensures the optimization target is physically attainable. Second, measuring behavioral quality at every timestep from positional and kinematic variables alone, rather than inferring it from system-level parameters, allows the reward signal to capture how each maneuver affects surrounding road users in real time. Third, treating smoothness as a distinct dimension alongside risk and flow preserves the inter-agent dynamics that define mixed-traffic driving. The objective is to learn a car-following policy that achieves the best demonstrated balance among risk, flow, and smoothness by grounding the learning target in naturalistic behavior rather than designer-specified rewards.

In a companion study~\citep{ELAYAN2026105782}, we analyzed complete events in recorded Third Generation Simulation (TGSIM) trajectories and constructed a Pareto surface representing the best demonstrated trade-offs across risk, flow, and smoothness. The present paper builds on that foundation by reformulating the metrics for real-time calculation from positional and kinematic variables only and using the empirical surface as a reward reference for reinforcement learning (RL) control. We define behavioral alignment as the degree to which individual vehicles jointly satisfy all three dimensions, and quantify it through dimension scores, threshold violation rates, and co-occurring violation rates. Each simulated AV follows the Intelligent Driver Model (IDM) with parameters modulated by the Extended Asymmetric Behavior (EAB) model~\citep{ZHONG2024104667}, giving each vehicle a distinct behavioral profile before learning. A Soft Actor-Critic (SAC) agent then adjusts time headway and comfortable deceleration on top of this base logic, steering each vehicle toward the empirical behavioral alignment without collapsing individual behavioral differences. The contribution is a connection between empirical behavioral analysis and control: the Pareto surface used to characterize observed vehicle behavior becomes the reference for improving it.

Because the behavioral metrics are derived entirely from vehicle kinematics and positions, they provide a common basis for applying the framework across road environments. We evaluate whether the learned policy transfers without retraining or readaptation across five geometrically and operationally distinct scenarios covering several Highway Capacity Manual facility types: stop-controlled intersections, signalized intersections with multimodal conflict, signalized arterial corridors, basic freeway segments, and freeway weaving sections. The TGSIM trajectory data ground the empirical surface, while evaluation across these five environments tests whether the learned behavioral alignment generalizes beyond the conditions from which it was derived.

\section{Related Work}

Multi-objective formulations for autonomous driving have been explored through trajectory and path planning~\citep{T_Z_Ma_2019, 10580383}, model predictive control (MPC) for smoother lateral dynamics~\citep{10451760}, and evolutionary optimization including quantum-enhanced approaches for large-scale problems~\citep{Ejalonibu_2025, 8752412}. These studies establish that driving involves inherent trade-offs across risk, efficiency, and comfort, but they define the objective space analytically rather than deriving it from observed behavior. The trade-off structure is assumed, not learned.

RL has become a primary tool for AV longitudinal control. Deep deterministic policy gradients and hierarchical frameworks produce stable and efficient car-following behavior~\citep{machines12120861, 10988655}, while formulations such as EnsembleFollower and EcoFollower combine safety, comfort, and energy objectives within the training reward~\citep{HART2024104486, 10920014}. Bilateral and cooperative approaches have further demonstrated string stability improvements and fuel reduction beyond human driving~\citep{11091188}. Safe RL extensions address the constraint side of the problem: dual-agent and contrastive risk prediction models integrate safety layers into policy learning~\citep{9981831, zhang2022}, while Lyapunov-based and uncertainty-aware approaches impose formal guarantees on trajectory feasibility~\citep{jeddi2021, Babak_Esmaeili_2025}. However, these methods construct their reward functions from engineering judgment. The weights assigned to each objective, the functional form of the reward, and the normalization of competing metrics all embed implicit assumptions about what constitutes good driving.

Multi-objective reinforcement learning (MORL) addresses this limitation by optimizing several objectives simultaneously rather than combining them into a single score. Actor-critic architectures have been used to learn Pareto fronts for end-to-end driving~\citep{9564464}, evolutionary and adversarial methods such as EvaDrive enhance preference diversity and adaptability~\citep{jiao2025evadrive}, and efficient front discovery techniques reduce computational complexity in multi-objective Markov Decision Processes~\citep{li2025exactparetomdps, Yeung_2023}. These algorithms formalize how agents can approximate optimal trade-offs, but the trade-offs themselves are learned only from the simulator's dynamics. They are not grounded in how human drivers and AVs actually behave in real traffic.

Balancing risk and flow in real time has received dedicated attention. Studies model risk as prediction uncertainty and timing trade-offs, identifying critical reaction horizons near 1.5 seconds for the safety-flow balance~\citep{10528252}. Robust control and dynamic risk management frameworks adjust risk tolerance in real time to avoid over-conservatism~\citep{Edouard_Leurent_2020, 9603659}, while game-theoretic and MPC-based strategies dynamically allocate safety margins in mixed traffic~\citep{Karbasi_2024, wevj16090544}. At the analytical level,~\cite{Li2022TRB} derives a closed-form solution for linear car-following control showing that reducing headway necessarily increases both collision risk and string instability. These works refine real-time balancing of risk against mobility or flow. However, they operate on controller parameters or system-level dynamics rather than on per-timestep behavioral scores, and none incorporates smoothness as a distinct optimization objective.

A parallel line of work extends AV control into interactive and socially aware domains. Social Value Orientation and game-theoretic models incorporate human behavioral norms into planning~\citep{9826385, 10494558}, and prediction-aware RL and Stackelberg game frameworks model pedestrian and driver interactions as cooperative or competitive tasks~\citep{10292587, 9271859}. Consensus-based control and multi-agent RL have demonstrated improved stability and throughput in mixed traffic~\citep{Vinitsky2023Optimizing}, and simulation-to-real research has begun calibrating multi-objective models from empirical datasets such as I-24 and Waymo~\citep{10421828, kazemkhani2025}. However, these studies use empirical data only to make the simulation more realistic. The data is not used to directly define what the RL agent should optimize.

The gap this paper addresses is the absence of a method that derives the multi-objective trade-off structure from real driving data and uses it for policy learning. Existing approaches either define objectives analytically, learn trade-offs within simulation, or calibrate simulators from data without closing the loop to control. Our framework bridges these by constructing an empirical Pareto surface from AV trajectory data and using it to guide RL toward demonstrated, physically grounded behavioral trade-offs.

\section{Contributions}
The contributions of this paper include:

\begin{enumerate}
    \item A framework that connects empirical behavioral observation to policy learning through a reward derived from the best achievable trade-offs, replacing hand-crafted reward functions with a data-driven learning target.
    
    \item A real-time reformulation of behavioral alignment metrics, spanning risk, flow, and smoothness, using only instantaneous positional and kinematic observables. This reformulation enables the same metric definitions to operate in both trajectory analysis and closed-loop simulation, and extends to onboard deployment.

    \item A demonstration that a single behavioral alignment-aware policy transfers to unseen traffic scenarios without retraining and produces context-dependent behavioral strategies that were neither programmed nor demonstrated during training but emerged from the interaction between a kinematic state representation and an empirically grounded reward signal.

    \item An open-source toolkit spanning the full pipeline from raw trajectory processing through metric computation, Pareto surface construction, domain adaptation, policy training, and evaluation, enabling researchers to reproduce the results presented here or apply the framework to new datasets and simulation environments with minimal reconfiguration.
    
\end{enumerate}

\section{Methods}

\begin{figure}[!ht]
\centering
\includegraphics[width=0.99\textwidth]{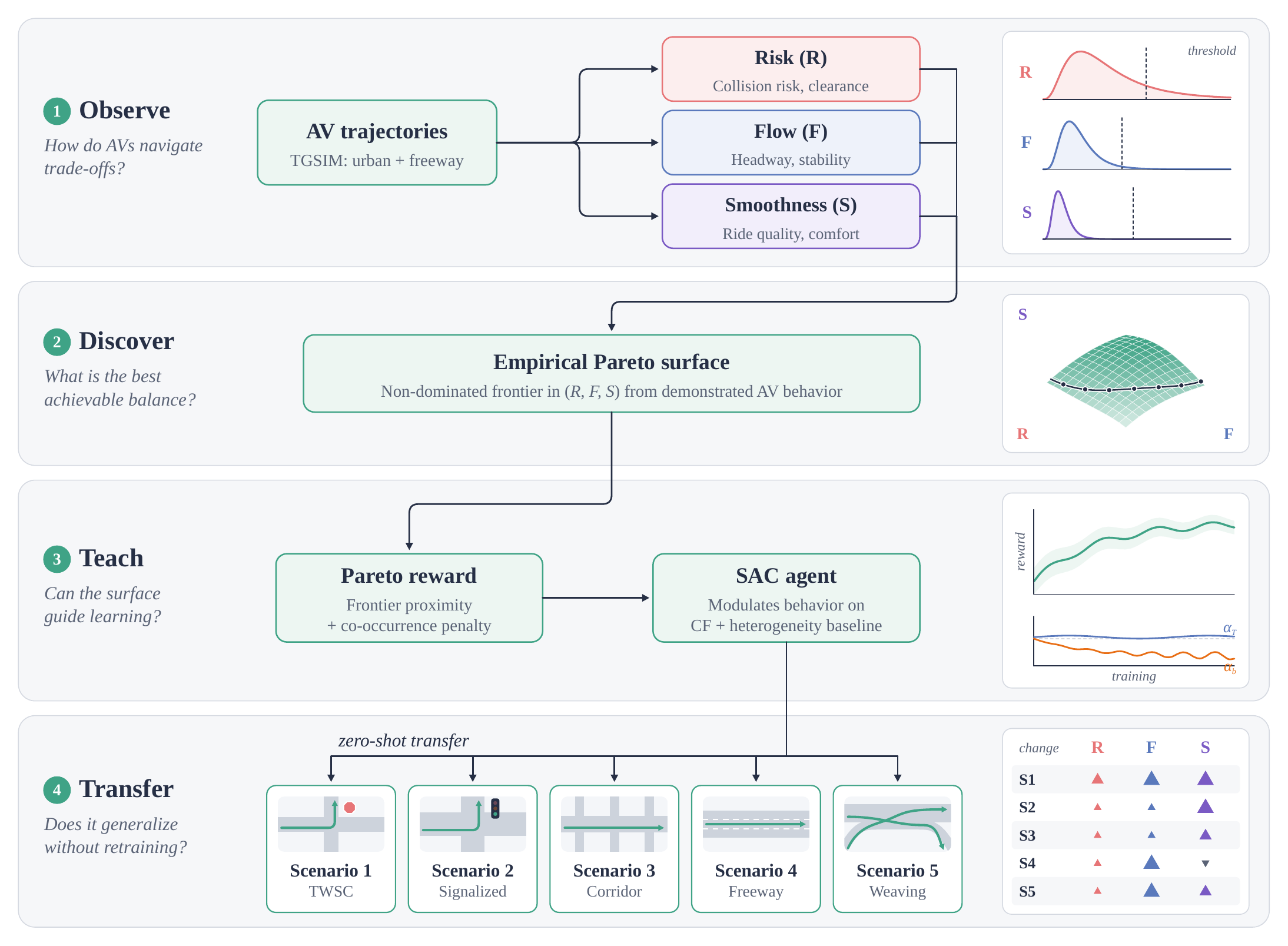}
\caption{Overview of the proposed framework. Behavioral metrics extracted from naturalistic AV trajectories define an empirical Pareto surface encoding the best demonstrated trade-offs across risk, flow, and smoothness. This surface serves as the reward reference for a SAC agent that learns context-sensitive car-following modulation in simulation. The trained policy is evaluated on five unseen scenarios without retraining.}
\label{fig:framework}
\end{figure}

This section describes the pipeline from behavioral measurement to policy learning. It begins with the six metrics that quantify risk, flow, and smoothness in real time. It then covers the construction of the empirical Pareto surface from naturalistic data and the quantile mapping that adapts its coordinate system to the simulation domain. Finally, it details the reward structure, the simulation environment, the layered control architecture, and the training procedure. Figure~\ref{fig:framework} provides an overview of the full pipeline.

\subsection{Metrics for Behavioral Alignment}

The alignment framework requires a set of behavioral metrics that span the risk, flow, and smoothness dimensions. These metrics are not proposed as definitive descriptors of AV behavior; they are the operationalization required to carry the pipeline from trajectory data to a quantifiable Pareto surface. A broader exploration of candidate metrics and their suitability across dimensions is presented in our companion work~\citep{ELAYAN2026105782}. In this study, we select the subset that satisfies three requirements:

\begin{itemize}
    \item \textit{Kinematic derivability}: Metrics must be computable from instantaneous positions, speeds, and accelerations alone. This ensures the same metric definitions apply across trajectory datasets, simulation network, and any onboard perception system.
    \item \textit{Defensible thresholds}: There must be a boundary between acceptable and violating behavior that is grounded in established values from the literature or derived through principled statistical methods rather than set arbitrarily. The specific thresholds adopted here are not proposed as universal standards; they are the values needed to instantiate the framework for the TGSIM dataset and carry it through to policy learning. A different dataset or application context may warrant different values, and the framework accommodates this without structural change.
    \item \textit{Real-time computability}: Metrics must be computable at every timestep without requiring aggregation over long horizons or access to complete trip information and future timesteps. This ensures derivation from trajectory datasets can be adapted in real-time simulation and learning/decision making applications.
\end{itemize}

The resulting configuration uses six metrics across three dimensions: GSSM risk and PET for risk, time headway and string stability gain for flow, and absolute jerk and deceleration intensity for smoothness. The following subsections describe each metric and its behavioral alignment threshold. Table~\ref{tab:policy_thresholds} summarizes the full configuration.

\subsubsection{Risk: Generalized Surrogate Safety Measure}

Collision risk is quantified using a variant of the Generalized Surrogate Safety Measure (GSSM) introduced by~\cite{jiao2026learning}. GSSM models the context-conditioned distribution of spacing between road users and defines risk as the degree to which an observed spacing deviates from what is typical in that context. 

While the original GSSM requires lane geometry, detection zone specifications, environmental attributes, or historical kinematic sequences, our formulation uses only instantaneous positions and velocities. This transformation ensures the model can score interactions in any simulation network and, by extension, onboard any vehicle with access to surrounding positions and speeds. At each timestep, surrounding agents within a three-second speed-dependent detection range are identified, and each AV-agent pair is characterized by an 18-dimensional kinematic feature vector capturing relative and absolute motion states, proximity rank, heading alignment, local traffic entropy, and road user type. Details of the 18 features are provided in Appendix A.

Spacing conditioned on these features is modeled as lognormally distributed, with parameters estimated by a two-hidden-layer neural network (128 and 64 units) trained via negative log-likelihood on the TGSIM dataset. The model achieved a mean absolute error of 2.32\,m and a median absolute error of 1.50\,m on a held-out test set comprising eight AVs not seen during training. The risk score $M$ for an observed spacing $s^*$ in context $X$ is:

\begin{linenomath}
\begin{equation}
M(s^*, X) = \log_{10}\!\left(\frac{\ln 0.5}{\ln\, \Pr(S > s^* \mid X)}\right)
\end{equation}
\end{linenomath}

$M = 0$ corresponds to the median predicted spacing for that context. As observed spacing falls below the median, $M$ increases, with higher values indicating greater risk. The maximum $M$ across all detected AV-agent pairs at each timestep defines the AV’s instantaneous risk score.

A three-component Gaussian mixture model was fitted to the distribution of positive $M$ values. The three components, ordered by increasing mean $M$, separate the distribution into a dominant low-risk mode, a moderate mode, and a sparse high-$M$ tail. The labels reflect their position in the distribution rather than predefined risk categories. The crossover between the moderate and sparse-$M$ components occurs at $M = 2.07$. This value serves as the behavioral alignment threshold; any AV-timestep with $M > 2.07$ is classified as a risk violation. 7.2\% of AV-timesteps in the TGSIM data are classified as violations.

\subsubsection{Risk: Post-Encroachment Time}

Post-Encroachment Time (PET) captures the temporal margin between successive occupancies of the same spatial zone by different road users. A PET event is registered when any road user occupies a position the AV previously occupied, with the PET value equal to the elapsed time between the two occupancies. The minimum PET across all detected encroachments defines the AV's instantaneous PET score. A behavioral alignment threshold of 2.25\,s was adopted, below which the temporal clearance falls into the slight conflict category~\citep{9069432}. PET was preferred over Time-to-Collision (TTC) because the latter works in a similar way to GSSM. TTC relies on projected motion vectors, so it would be unavailable at the same timesteps when GSSM is missing. PET uses a different mechanism, tracking successive occupancy of the same position, and therefore expands the availability of the risk dimension, which requires at least one metric to be available.

\subsubsection{Flow: Time Headway and String Stability Gain}

We quantify flow through two complementary metrics. 

\paragraph{\textbf{Time headway}} Captures the spacing dimension of car-following behavior. At each timestep, the AV's nearest forward leader is identified. The instantaneous time headway is computed as the bumper-to-bumper gap divided by the AV's speed. The behavioral alignment threshold was set at 4.0\,s, above which the AV is considered to be following inefficiently relative to the observed TGSIM population.

\paragraph{\textbf{String stability gain}}Measures whether acceleration disturbances amplify or attenuate as they propagate from the AV to its nearest follower. Once a follower is identified, we adopt a rolling energy-based formulation: the root-mean-square (RMS) acceleration of both the AV and its follower are computed over a trailing 5-second window, and the gain is defined as their ratio:

\begin{linenomath}
\begin{equation}
G(t) = \frac{\mathrm{RMS}\big(a_{\mathrm{follower}},\; [t{-}5,\, t]\big)}{\mathrm{RMS}\big(a_{\mathrm{AV}},\; [t{-}5,\, t]\big)}
\end{equation}
\end{linenomath}

Values of $G \leq 1$ indicate that the follower dampens the AV's acceleration variability (string-stable behavior), while $G > 1$ indicates amplification. The behavioral alignment threshold was set at $G = 1.0$, the theoretical stability boundary.

\subsubsection{Smoothness: Jerk and Deceleration Intensity}

The smoothness dimension captures how smoothly an AV executes longitudinal control, which directly affects ride comfort and the predictability of the AV's behavior to surrounding road users. We quantify this through two complementary metrics.

\paragraph{\textbf{Jerk}} Is the time derivative of acceleration, computed via finite differences at 10\,Hz rate. Following prior work on ride comfort~\citep{Genser_2021, FENG2017125}, an absolute jerk threshold of 2.5\,m/s$^3$ defines the behavioral alignment violation boundary, above which longitudinal control is considered abrupt.

\paragraph{\textbf{Deceleration intensity}} Captures the magnitude of braking at each timestep. A behavioral alignment threshold of 2.0\,m/s$^2$ is adopted, reflecting the level at which braking becomes perceptible and potentially uncomfortable for occupants and surrounding road users~\citep{Moon01082008, bae2022selfdrivinglikehumandriver}.

\subsection{Behavioral Alignment Framework}

Behavioral alignment is defined as the simultaneous satisfaction of risk, flow, and smoothness objectives. We represent each behavioral observation as a three-dimensional objective vector $\mathbf{x}_i = (R_i, F_i, S_i)$, where risk ($R$) captures collision risk and temporal clearance, flow ($F$) captures car-following performance and disturbance propagation, and smoothness ($S$) captures the smoothness of longitudinal control.

This formulation is independent of specific vehicle platforms, automation levels, or road geometry. It evaluates observable behavior rather than system design, and the three dimensions can be populated by different constituent metrics depending on the operational context. 

Each metric is associated with a behavioral alignment threshold (Table~\ref{tab:policy_thresholds}), drawn from established literature or calibrated from the empirical distribution in the TGSIM data.

\begin{table}[h!]
\centering
\caption{Behavioral alignment thresholds for the selected behavioral metrics.}
\label{tab:policy_thresholds}
\begin{tabular}{lcccccc}
\toprule
& GSSM ($M$) & PET & Headway & String Stability & $|$Jerk$|$ & Decel.\ Intensity \\
\midrule
Dimension & Risk & Risk & Flow & Flow & Smoothness & Smoothness \\
Threshold & 2.07 & 2.25\,s & 4.0\,s & 1.0 & 2.5\,m/s$^3$ & 2.0\,m/s$^2$ \\
\bottomrule
\end{tabular}
\end{table}

Behavioral alignment is quantified through three complementary lenses. First, each dimension receives a continuous \emph{objective score} reflecting how favorably the AV's metrics compare to the observed population. Second, the rate at which individual thresholds are exceeded, or \emph{violation rate}, captures how often behavior falls outside acceptable bounds within each dimension. Third, the rate at which violations co-occur across two or more dimensions simultaneously, or \emph{co-occurrence rate}, captures compound behavioral failure. Together, these three measures define the evaluation criteria for the learning surface, reward signal for policy learning, and learned policy performance.

\subsection{Pareto Optimality and the Trade-Off Surface}

Threshold-based behavioral alignment provides a binary view of compliance. To capture the continuous trade-offs among objectives, we construct an empirical Pareto surface from the observed data. This surface represents the best achievable combinations of risk, flow, and smoothness as demonstrated by real AV behavior, and serves as the behavioral reference for the RL reward.

\subsubsection{Rank-Based Normalization}

Behavioral metrics differ in scale, distribution shape, and tail behavior. Min-max normalization compresses skewed distributions toward one end of the $[0,1]$ interval, obscuring meaningful variation in the range where most observations lie. We instead adopt rank-based normalization: each metric value is replaced by its empirical percentile rank within the dataset, so that each metric's values are evenly spread across [0,1] regardless of how skewed or concentrated the original distribution may be. This ensures that a vehicle at the median of one metric receives the same normalized score as a vehicle at the median of another, without requiring caps, transformations, or per-metric tuning decisions.

For metrics where higher values indicate worse performance (GSSM, headway, gain, jerk, deceleration), the score is defined as $1 - \text{rank}$. For PET, where higher values indicate safer behavior, the score is the rank directly. Composite dimension scores are computed as the mean of their constituent metrics:

\begin{linenomath}
\begin{equation}
\label{eq:sei_coordinates}
\begin{aligned}
    R_i &= \text{mean}\!\left(1 - \text{rank}(\text{GSSM}_i),\; \text{rank}(\text{PET}_i)\right), \\
    F_i &= \text{mean}\!\left(1 - \text{rank}(\text{Headway}_i),\; 1 - \text{rank}(\text{Gain}_i)\right), \\
    S_i &= \text{mean}\!\left(1 - \text{rank}(|\text{Jerk}|_i),\; 1 - \text{rank}(\text{Decel}_i)\right).
\end{aligned}
\end{equation}
\end{linenomath}

When a constituent metric is unavailable at a given timestep, the dimension score is computed from the remaining term. Observations where fewer than two of the three dimensions can be evaluated are excluded. When exactly one dimension is missing, it is imputed using distance-weighted $k$-nearest neighbors within the same dataset group.

\subsubsection{Pareto Eligibility}

A vehicle may achieve a high score in one dimension while violating thresholds in others. Rather than excluding observations with threshold violations outright, we handle violations through a co-occurrence penalty that scales quadratically with the number of violated dimensions. An observation violating $k$ dimensions incurs a penalty of $0.1k^{2}$ applied uniformly to all three composites. This design ensures observations with one violation remain eligible (penalty = 0.1) but are pushed away from the frontier, while severe or multi-dimensional violations receive disproportionately large penalties (0.4 and 0.9 for $k=2$ and $k=3$, respectively) that effectively remove them from contention. A floor of 0.5 on each composite further guarantees that no Pareto-optimal point exhibits a critically weak dimension. These guards, combined with the absence of reported crashes in the data, ensure the Pareto surface represents attainable, non-critical driving behavior. One can notice, however, that attainable behavior need not be observed behavior: by the nature of data-driven methods, the surface is drawn only from what is observed, and behavior that is attainable yet unobserved might even be superior. Our framework recognizes this on three fronts. First, the Pareto-optimal points define a frontier for a minimum target, not a ceiling. The agent optimizes proximity to the that frontier, but nothing prevents it from exceeding it. Second, we purposely rely on observed good behavior, as it is simple, efficient, and practical to implement. Third, whenever new data are gathered, one can readily expand the Pareto frontier to take in the newly observed good behavior.


\subsubsection{Pareto Frontier Construction}

An observation $\mathbf{x}_a$ \textit{dominates} $\mathbf{x}_b$ if it is at least as good on all three dimensions and strictly better on at least one. The Pareto-optimal set $\mathcal{P}$ contains all non-dominated observations among the eligible points, representing the best empirically demonstrated trade-offs.

A convex hull is fitted to the Pareto-optimal points in the three-dimensional objective space. The upper facets of this hull form the Pareto frontier. This frontier represents the empirical boundary of achievable behavior: points below it indicate suboptimal trade-off navigation, while proximity indicates that the vehicle is operating near the best observed balance across all three objectives. The convex hull formulation is compact and computationally efficient to query, making it suitable for real-time reward evaluation during RL training.

\subsection{Simulation Environment}
\label{subsec:env}

The training network was constructed in SUMO using OpenStreetMap data, comprising an arterial network with three signalized intersections and an extended uninterrupted-flow segment. This configuration was selected to expose the learning agent to a range of kinematic regimes and vehicle interaction dynamics within a single environment: stop-and-go cycles at signals, and car-following on the arterial with occasional free-flow movement. Background traffic includes passenger vehicles, trucks, buses, bicycles, motorcycles, and pedestrians, generated through SUMO's randomTrips utility at densities calibrated to produce realistic demand without excessive congestion.

\begin{figure}[!ht]
\centering
\includegraphics[width=0.99\textwidth]{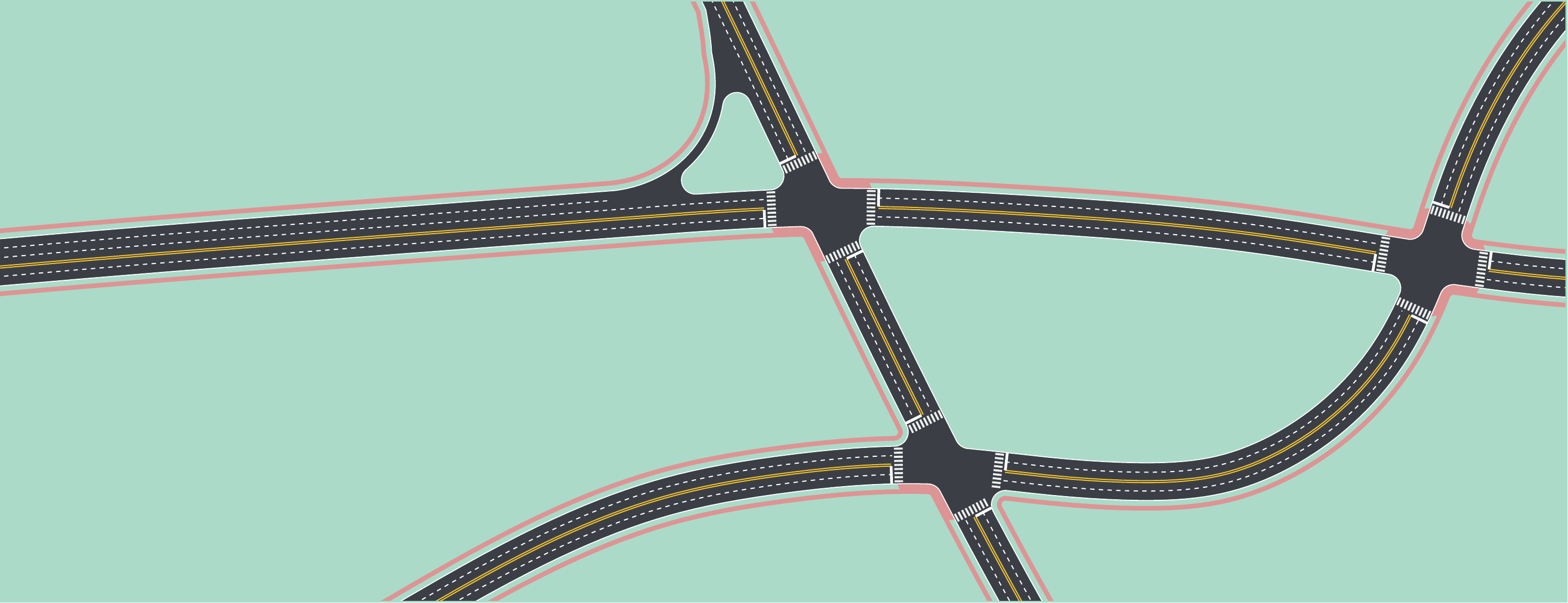}
\caption{The training network.}
\label{fig:sumo_network}
\end{figure}

All vehicles follow the Intelligent Driver Model (IDM) for longitudinal control~\citep{treiber2000idm}. The Intelligent Driver Model~\citep{treiber2000idm} computes the acceleration $\dot{v}$ as:

\begin{linenomath}
\begin{equation*}
\dot{v} = a \left[ 1 - \left( \frac{v}{v_0} \right)^\delta - \left( \frac{s^*(v, \Delta v)}{s} \right)^2 \right]
\end{equation*}
\end{linenomath}

\noindent where $v$ is the current speed, $v_0$ is the desired speed, $s$ is the current gap, and $\delta$ is the free acceleration exponent. The desired gap $s^*$ is:

\begin{linenomath}
\begin{equation*}
s^*(v, \Delta v) = s_0 + v T + \frac{v \Delta v}{2\sqrt{ab}}
\end{equation*}
\end{linenomath}

\noindent where $\Delta v$ is the speed difference with the leading vehicle. The IDM parameter values are provided in Table~\ref{tab:params}.

\begin{table}[!ht]
\centering
\caption{IDM calibration parameters. Baseline means ($\mu$) for both fleets from~\cite{10078438}. HDV dispersion and bounds from~\cite{Schrader2024}. AV variability introduced via the EAB framework~\citep{ZHONG2024104667}.}
\label{tab:params}
\begin{tabular}{l c c c}
\hline
Parameter & HDV ($\mu \pm \sigma$) & AV Baseline ($\mu$) & Bounds [LB, UB] \\
\hline
Time Headway $T$ (s) 
& $1.17 \pm 1.07$ & 1.55 & [0.1, 5.0] \\
Minimum Spacing $s_0$ (m) 
& $3.28 \pm 2.34$ & 5.22 & [0.1, 10.0] \\
Maximum Acceleration $a$ (m/s$^2$)
& $1.84 \pm 1.27$ & 1.87 & [0.1, 6.0] \\
Comfortable Deceleration $b$ (m/s$^2$)
& $1.29 \pm 1.86$ & 1.02 & [0.1, 7.0] \\
Free Acceleration Exponent $\delta$
& \multicolumn{3}{c}{Fixed at 4 (standard value)} \\
\hline
\end{tabular}
\end{table}

Baseline parameters for AVs are derived from urban traffic calibrations by~\cite{10078438}. For human-driven vehicles (HDVs), individual parameter values are sampled from truncated normal distributions adopted from~\cite{Schrader2024}. Table~\ref{tab:params} summarizes the calibration values for both fleets.

For AVs, the baseline parameters are held at their calibrated means (Table~\ref{tab:params}). Behavioral heterogeneity is then introduced through the EAB framework proposed by~\cite{ZHONG2024104667}. The EAB model captures heterogeneity in dynamic response to a disturbance. It scales Newell’s simplified car-following model parameters, response time $\tau$ and minimum spacing $\delta$, by $\eta(t)$, time-dependent variation known as the reaction pattern. The model reproduces the concave, convex, and composite reaction patterns documented in empirical adaptive cruise control (ACC) data.
We adapt it to IDM by applying the same multiplier $\eta(t)$ to the corresponding IDM parameters $T$ and $s_0$. Each AV’s response to a detected leader disturbance is then governed by:

\begin{linenomath}
\begin{equation}
T_i(t) = \eta_i(t) \cdot T, \qquad s_{0,i}(t) = \eta_i(t) \cdot s_0
\end{equation}
\end{linenomath}

\begin{figure}[!ht]
\centering
\includegraphics[width=0.72\textwidth]{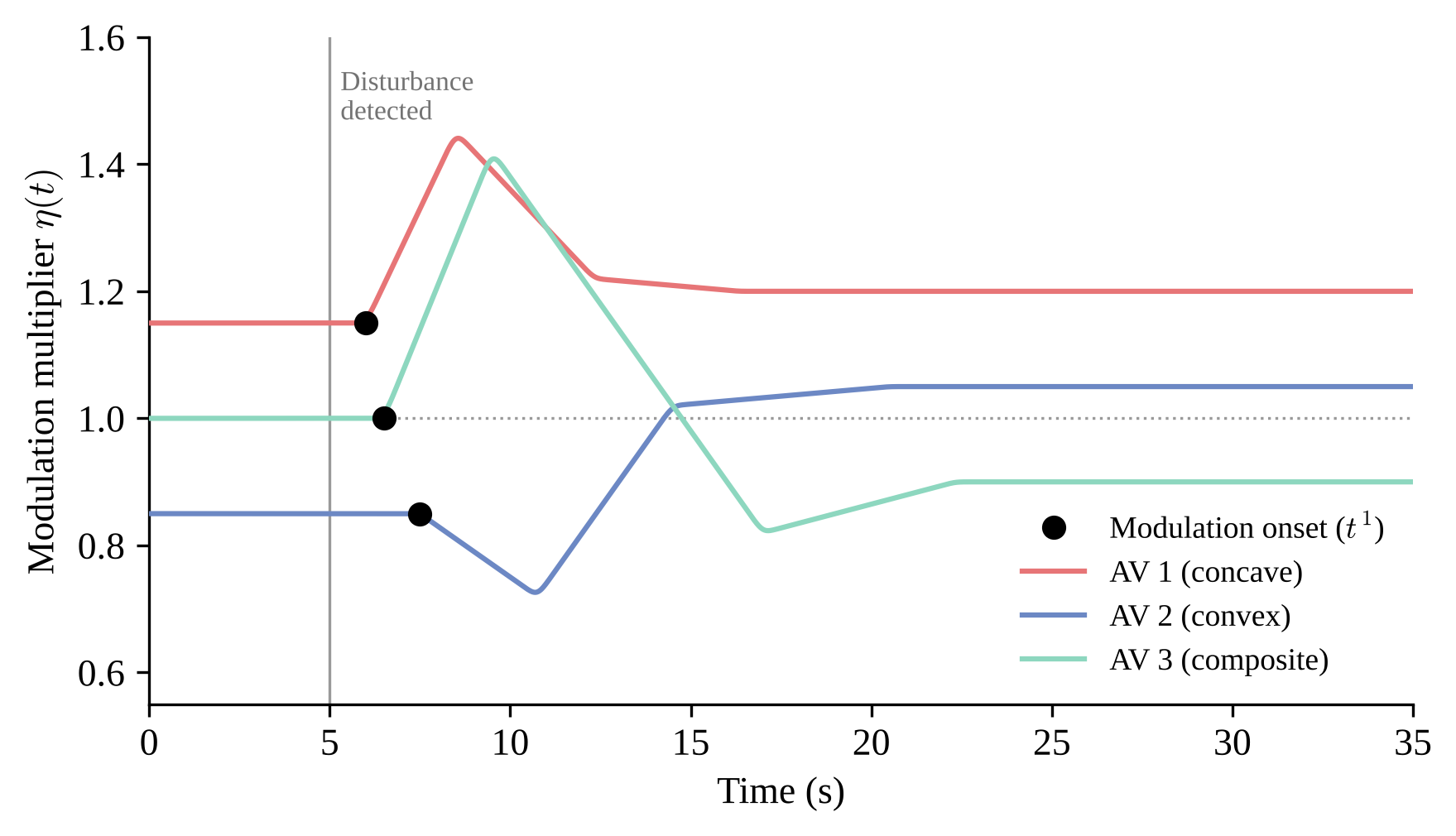}
\caption{Illustrative EAB modulation profiles for three AVs with independently sampled parameters. Each AV begins modulating at its own onset time $t^1$, after which the multiplier $\eta(t)$ evolves according to independently sampled transition slopes and equilibrium levels, producing concave, convex, or composite reaction patterns.}
\label{fig:eab_profiles}
\end{figure}

The multiplier evolves through a piecewise function defined by four equilibrium levels ($\eta^0, \dots, \eta^3$), three transition slopes ($\epsilon^0, \epsilon^1, \epsilon^2$), and a reaction onset time ($t^1$). These parameters are independently sampled from uniform distributions for each AV at departure: $\eta^k \sim \text{Uniform}(0.5, 1.5)$, $\epsilon^k \sim \text{Uniform}(-0.15, 0.15)$, and $t^1 \sim \text{Uniform}(0, 25)$. The EAB modulation is activated when the AV detects a leading vehicle decelerating beyond 0.5\,m/s$^2$, a threshold selected to distinguish deliberate braking from normal speed fluctuations in simulation. The EAB modulation captures the dynamic response to this disturbance rather than steady-state car-following (Figure~\ref{fig:eab_profiles}).

The simulation uses a timestep of 0.1\,s. Collision detection is disabled (\texttt{collision.action = none}) to allow the car-following model to govern spacing naturally without SUMO's emergency braking override, which would introduce jerk and deceleration artifacts unrelated to the AV's behavioral policy. Teleportation of blocked vehicles is also disabled (\texttt{time-to-teleport = -1}). Lane-changing follows SUMO's default LC2013 model with default parameters; the RL agent does not control lateral behavior. 

\subsection{Pareto-Guided Soft Actor-Critic for AV Behavior Modulation}

AV behavior adaptation is formulated as a continuous-control RL problem in which the vehicle modulates its longitudinal car-following parameters to navigate empirical trade-offs among risk, flow, and smoothness. Rather than optimizing a single scalar objective, the agent evaluates its realized behavior relative to the empirical Pareto frontier derived from real AV trajectories.

\subsubsection{State, Action, and Control Architecture}

The problem is modeled as a Markov Decision Process $\mathcal{M} = (\mathcal{S}, \mathcal{A}, \mathcal{P}, r, \gamma)$. The state $s_t \in \mathcal{S}$ is a 10-dimensional vector normalized to $[0, 1]$:

\begin{equation}
\label{eq:state_vector}
s_t = \left[\; \tilde{M}_t,\; \widetilde{\text{PET}}_t,\; \tilde{v}_t,\; \tilde{g}_t,\; \widetilde{\Delta v}_t,\; \tilde{a}_{L,t},\; \tilde{n}_t,\; \tilde{\eta}_t,\; \tilde{\alpha}_{\tau,t-1},\; \tilde{\alpha}_{b,t-1} \;\right]
\end{equation}

\noindent where $M_t$ is the GSSM risk, $\text{PET}_t$ is the post-encroachment time (set to its upper bound when no encroachment is detected), $v_t$ is ego speed, $g_t$ is gap to leader, $\Delta v_t$ is relative speed, $a_{L,t}$ is leader acceleration, $n_t$ is density within a speed-dependent detection range (three-second travel distance, clipped to $[20, 150]$\,m), $\eta_t$ is the current EAB multiplier, and $\alpha_{\tau,t-1}$, $\alpha_{b,t-1}$ are the previous modulation factors. Each component is scaled to $[0, 1]$ using fixed ranges derived from the physical bounds of the variable.

The action $a_t \in \mathcal{A} \subset \mathbb{R}^2$ consists of two modulation factors that the agent adjusts at every timestep: $\alpha_\tau$, which scales the AV's time headway, and $\alpha_b$, which scales its comfortable deceleration. The actor network outputs two continuous values, each passed through a hyperbolic tangent function to bound them within $[-1, 1]$. These bounded outputs are then linearly rescaled to the physically meaningful range $[0.3, 2.0]$:

\begin{linenomath}
\begin{equation}
\label{eq:action_map}
\alpha = 0.3 + (a + 1) \times 0.85, \qquad a \in [-1, 1]
\end{equation}
\end{linenomath}

\noindent values below 1.0 tighten the parameter (shorter headway or softer braking), and values above 1.0 relax it (longer headway or firmer braking). The bounds prevent degenerate behavior: $\alpha = 0.3$ represents the tightest feasible setting, and $\alpha = 2.0$ the most relaxed.

These two controls target different dimensions of longitudinal behavior. Time headway governs how closely the AV follows its leader, affecting the balance between risk and flow. Comfortable deceleration governs how willingly the AV brakes, primarily affecting smoothness through jerk and deceleration intensity. While the two parameters interact within the IDM acceleration equation, each one dominates a distinct aspect of the behavioral response. The EAB multiplier and the RL modulation serve different purposes. EAB captures the heterogeneous, stochastic reaction dynamics that each AV carries from departure. The RL agent learns on top of this baseline to steer the resulting behavior toward the alignment surface. Adjusting $T$ and $s_0$ directly would collapse the two roles into one and eliminate the pre-existing behavioral heterogeneity that EAB provides. The RL agent operates on a separate channel, and its raw outputs are smoothed using exponential moving averages with asymmetric time constants before being applied:

\begin{equation}
\label{eq:smoothing}
\bar{\alpha}_{\tau,t} = 0.85 \cdot \bar{\alpha}_{\tau,t-1} + 0.15 \cdot \alpha_{\tau,t}, \qquad
\bar{\alpha}_{b,t} = 0.60 \cdot \bar{\alpha}_{b,t-1} + 0.40 \cdot \alpha_{b,t}
\end{equation}

\begin{equation}
\label{eq:control}
T_t = 1.55 \cdot \eta_t \cdot \bar{\alpha}_{\tau,t}, \qquad
b_t = 1.02 \cdot \bar{\alpha}_{b,t}
\end{equation}

The heavier smoothing on $\bar{\alpha}_\tau$ reflects the physical reality that headway changes propagate through the traffic stream and should evolve gradually, while deceleration adjustments must respond more quickly to immediate safety demands. The raw values are retained in the state vector, ensuring that the policy observes its own intentions but the vehicle responds gradually.

\subsection{Reward Structure and Domain Adaptation}

After each control step, the six behavioral metrics are computed from the resulting vehicle state and mapped to the objective space $(R, F, S)$ using the rank-based normalization described earlier. The Pareto surface encodes trade-off constraints that emerged from real vehicles operating in real traffic. It provides an external behavioral reference that cannot be derived from the simulation model alone, and anchoring the reward to this surface ensures that the agent learns toward demonstrated, physically grounded trade-offs rather than artifacts of the simulator.

\subsubsection{Domain Adaptation via Quantile Mapping}

Because the simulation produces metric distributions that differ systematically from the naturalistic data, a domain adaptation step is required to place simulated behavior in the same coordinate system as the empirical frontier. A baseline simulation is first run without RL to collect the distribution of each metric under an IDM modulated by only EAB. The empirical cumulative distribution function (ECDF) of each metric in both the TGSIM data and the baseline simulation are then used to construct a quantile-quantile mapping. Each simulated metric value is ranked against the baseline simulation distribution. For example, an AV whose headway exceeds 60\% of baseline observations receives a rank of 0.60, which maps to the same position in the Pareto objective space as a TGSIM AV at the 60th percentile of the naturalistic distribution. The absolute values need not match across domains; what matters is relative standing within each population. This preserves the shape and trade-off structure of the empirical frontier while accommodating the systematic distributional differences between simulation and real-world driving.

Alignment thresholds are translated through the same mapping. Each TGSIM threshold is located at its percentile in the TGSIM distribution, and the simulation value at that same percentile becomes the effective threshold during training (Table~\ref{tab:qq_thresholds}). This ensures that the fraction of baseline timesteps classified as violations in simulation matches the fraction observed in the naturalistic data.

\begin{table}[!ht]
\centering
\caption{Alignment thresholds in the TGSIM and simulation domains. Each 
simulation threshold is the value at the same TGSIM percentile, 
preserving relative violation rates across domains.}
\label{tab:qq_thresholds}
\begin{tabular}{l c c c}
\toprule
Metric & TGSIM Threshold & TGSIM Percentile & Simulation Threshold \\
\midrule
GSSM Risk ($M$)        & 2.07  & 93.2 & 8.205  \\
PET (s)                & 2.25  & 27.4 & 2.600  \\
Headway (s)            & 4.00  & 64.0 & 6.336  \\
String Stability Gain                   & 1.00  & 57.5 & 1.035  \\
$|$Jerk$|$ (m/s$^3$)   & 2.50  & 88.9 & 2.912  \\
Deceleration Intensity (m/s$^2$) & 2.00  & 90.1 & 1.020  \\
\bottomrule
\end{tabular}
\end{table}

\subsubsection{Co-Occurrence Penalty}

Before computing the reward, the risk, flow and smoothness scores are adjusted by a co-occurrence penalty. At each timestep, the number of dimensions in which at least one constituent metric exceeds its adapted threshold is counted. A quadratic penalty is subtracted from all three scores:

\begin{linenomath}
\begin{equation}
\label{eq:penalty}
R_t' = \max\!\left(R_t - 0.1 \cdot n_{\text{violated}}^2,\; 0\right), \quad \text{and similarly for } F_t',\; S_t'.
\end{equation}
\end{linenomath}

This means single-dimension violation incurs a penalty of 0.1, and two simultaneous violations incur 0.4. This embeds the alignment principle directly into the reward landscape: compound failures degrade the agent's position in objective space far more than isolated ones, creating a strong gradient away from states where multiple dimensions are simultaneously compromised.

\subsubsection{Reward Computation}

The reward combines a feasibility term penalizing distance from the frontier with a quality term that incentivizes balanced performance. The penalized scores $\mathbf{x}_t' = (R_t', F_t', S_t')$ from the co-occurrence adjustment define the agent's position in the objective space at each timestep:

\begin{linenomath}
\begin{equation}
r_t = -d(\mathbf{x}_t',\, \mathcal{F})^{0.5} + 0.5 \cdot \min(R_t',\, F_t',\, S_t')
\label{eq:reward}
\end{equation}
\end{linenomath}

\noindent where $d(\mathbf{x}_t', \mathcal{F})$ is the Euclidean distance from this point to the nearest upper facet of the convex hull frontier, and $\min(R_t', F_t', S_t')$ is the worst-performing dimension after penalty adjustment. The concave exponent (0.5) amplifies the reward gradient when the agent is near the frontier, providing a stronger learning signal for marginal improvements. The quality term steers the agent toward frontier regions where all three dimensions are jointly high, discouraging strategies that maximize one dimension at the expense of another.

When a constituent metric is unavailable at a given timestep (e.g., no leader detected for headway), the corresponding dimension score is carried forward from the last timestep at which it was computable. Timesteps where fewer than two dimensions can be evaluated produce no reward signal.

\subsection{Learning Algorithm}

The modulation problem has two properties that constrain the choice of learning algorithm. First, the action space is continuous: the agent outputs real-valued multipliers, not discrete mode selections. Second, simulation episodes are expensive, each requiring a full 3600-second SUMO run, so the algorithm must learn efficiently from limited experience. Soft Actor-Critic (SAC)~\citep{haarnoja2018, haarnoja2019} addresses both. It operates off-policy, meaning transitions collected 
during earlier episodes are stored in a replay buffer and reused for training long after they were generated, extracting more learning from each simulation run. It also maintains an entropy bonus that encourages the policy to explore diverse actions rather than committing prematurely to a narrow behavioral range, which is critical in a setting where the same state may warrant different responses depending on context that has not yet been fully experienced.

SAC uses an actor network that proposes actions and two critic networks that estimate the long-term value of taking an action in a given state. Two critics are maintained rather than one to prevent the agent from overestimating the value of its own actions, a known failure mode in continuous-control RL. At each update, the minimum of the two critic estimates is used, suppressing the overestimation bias. The actor maximizes the expected discounted return augmented by a policy entropy term $\mathcal{H}$:

\begin{linenomath}
\begin{equation}
\max_{\pi} \; \mathbb{E}_{(s_t, a_t) \sim \pi} \left[ \sum_{t=0}^{\infty} 
\gamma^t \left( r_t + \lambda \, \mathcal{H}(\pi(\cdot \mid s_t)) \right) \right]
\label{eq:sac_objective}
\end{equation}
\end{linenomath}

The discount factor $\gamma = 0.99$ weights future rewards nearly as heavily as immediate ones, encouraging the agent to choose actions whose benefits extend beyond the current timestep, for example, increasing headway now to avoid hard braking several seconds later. The entropy coefficient $\lambda$ controls how strongly the agent is encouraged to vary its actions. Rather than fixing $\lambda$ at a value that must be tuned per problem, SAC adjusts it automatically. It increases when the policy becomes too deterministic and decreases when it explores excessively, targeting an entropy level of $-\mathrm{dim}(\mathcal{A})=-2$. This heuristic, proposed in the original SAC formulation~\citep{haarnoja2019}, scales with the dimensionality of the action space. The critic networks maintain a slowly updating target copy, blended toward the current parameters at a rate of $\tau_{\text{soft}} = 0.005$ per update step, which stabilizes learning by preventing the value estimates from shifting too rapidly.

Training proceeds in parallel across 16 independent SUMO instances, each running a 3600-second episode with stochastic traffic demand and independently sampled EAB and IDM parameters. Transitions are aggregated into a shared replay buffer, from which the agent samples minibatches of 256 for up to 1000 gradient updates per training batch. The training loop is illustrated in Appendix B.

\section{Dataset}

The framework requires trajectory data from which behavioral metrics, alignment thresholds, and a Pareto surface can be derived. Any dataset with sufficient temporal resolution and diversity of traffic contexts can serve this role. We use two datasets from the TGSIM project as the case study for this work, selected for their high sampling rate (10\,Hz), multimodal agent coverage, and availability of AV trajectories across contrasting operational domains.

The Foggy Bottom dataset captures trajectories at four signalized intersections in an urban corridor in Washington, D.C., including 28 SAE Level~3 AVs operating alongside pedestrians, cyclists, and conventional vehicles. The I-395 dataset covers a 0.5\,km freeway segment with active merge and diverge zones, containing 21 SAE Level~2 AVs in single-lane car-following~\citep{fhwa2025tgsim, fhwa2025tgsim_i395}. Together, the two settings span low-speed urban interactions and higher-speed freeway operations, providing the variation needed to reveal trade-offs across the risk, flow, and smoothness dimensions.

These datasets carry limitations that bear on interpretation. The AV platforms are commercially deployed systems with proprietary control logic; our analysis relies on observable kinematics, not internal states. All vehicles were operated by trained safety drivers, likely biasing behavior toward caution. Frequent disengagements were reported during complex interactions, meaning the trajectories reflect a mixture of automated and driver-mediated control. None of this disqualifies the data for our purpose, which is to extract a plausible trade-off structure, not to define how AVs should ultimately behave. The framework is designed so that a richer or more representative dataset would replace, not invalidate, the surface derived here.

Raw trajectories were transformed into a unified coordinate system. Positions were smoothed using a Gaussian filter ($\sigma=1.0$), and velocity and acceleration were derived from the smoothed positions using numerical gradients. The processing pipeline is documented in our open-source \emph{\textcolor{blue}{\href{https://github.com/mselayan/morl-sac-av-alignment}{GitHub repository}}}.

\section{Results}

This section presents results in five stages. First, the empirical metric distributions from the TGSIM data are examined to establish the behavioral landscape from which the alignment surface is derived. Second, the Pareto surface and its properties are reported. Third, the SAC training process is analyzed, including convergence behavior and the effect of reward parameterization. Fourth, the trained policy is evaluated against the EAB-only baseline on the training network, with detailed comparisons across metrics, dimension scores, violation rates, and co-occurrence. Fifth, zero-shot transfer is assessed across five unseen Highway Capacity Manual scenarios, with per-sub-scenario breakdowns of policy performance and action-space adaptation.

\subsection{Empirical Metric Distributions}

\begin{figure}[!ht]
\centering
\includegraphics[width=\textwidth]{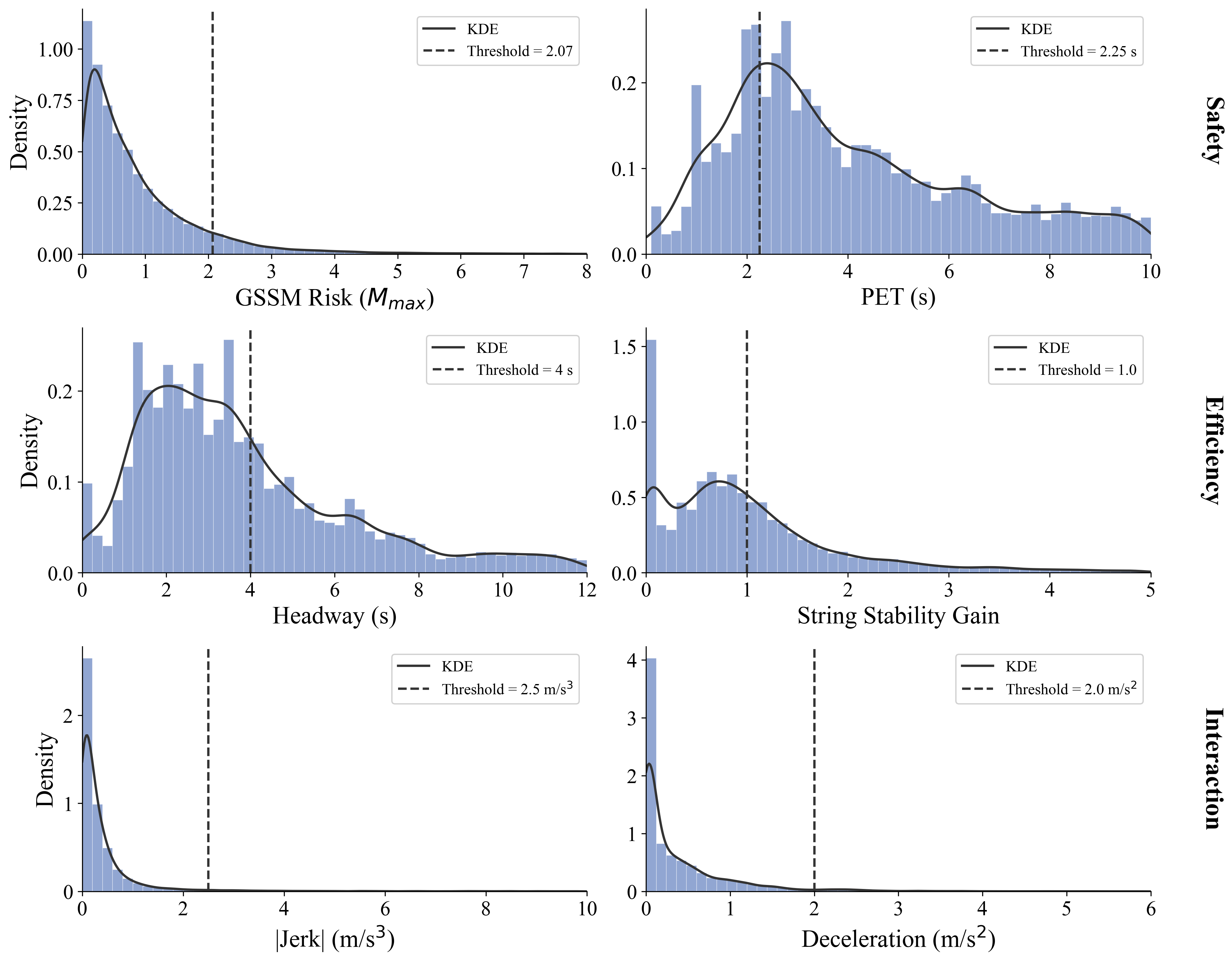}
\caption{Distributions of the six behavioral metrics across all AV-timesteps in the combined TGSIM dataset (Foggy Bottom and I-395). Dashed lines indicate alignment thresholds. Row labels denote the alignment dimension each metric pair represents.}
\label{fig:metric_distributions}
\end{figure}

Figure~\ref{fig:metric_distributions} shows the distributions of the six behavioral metrics across all AV-timesteps in the combined TGSIM dataset. These distributions characterize the behavioral patterns present in this particular dataset under its specific conditions: commercially deployed AV platforms, safety-driver operation, and the urban and freeway environments of the Foggy Bottom and I-395 sites. They are not presented as representative of AV behavior in general, and the thresholds derived from them (dashed lines) reflect the statistical structure of this data rather than universal standards. Their role is to operationalize the alignment framework and carry it through to surface construction and policy learning.

GSSM risk is concentrated near zero, with a heavy right tail extending beyond the 2.07 threshold. Most interactions are benign; the threshold isolates the approximately 7\% of timesteps where spacing is atypically close given the prevailing kinematic context. PET shows a broad distribution with a mode near 3.5\,s, and the 2.25\,s threshold captures encounters where temporal clearance is marginal.

Time headway exhibits a bimodal structure reflecting two regimes: close following below 2\,s and relaxed following above 4\,s. The 4.0\,s threshold separates efficient car-following from large gaps, whether due to conservative following or sparse traffic. String stability gain clusters near 1.0, the theoretical stability boundary, with a secondary mode above 1.0 indicating disturbance amplification in a subset of interactions.

Absolute jerk and deceleration intensity are both right-skewed, with the majority of timesteps reflecting smooth control. The 2.5\,m/s$^3$ jerk and 2.0\,m/s$^2$ deceleration thresholds mark the onset of abrupt longitudinal behavior that degrades ride quality and predictability.

\subsection{Empirical Pareto Surface}

A total of 43,694 AV-timesteps from the combined TGSIM dataset were processed through the rank-based normalization pipeline. After requiring at least two of the three dimensions to be evaluable, 23,344 timesteps remained.

Of the 23,344 scored observations, only 14 were identified as Pareto-optimal, representing 0.06\% of the candidate set. This extreme rarity confirms that simultaneous near-optimality across risk, flow, and smoothness is an exceptional outcome even in naturalistic AV driving. All 14 Pareto-optimal observations originate from the Foggy Bottom corridor. This is expected: the urban arterial environment produces a wider variety of car-following regimes (signal queuing, mid-block cruising, platoon formation and dissolution) than the steady-state freeway conditions on I-395, giving Foggy Bottom observations more opportunities to achieve non-dominated combinations across the three dimensions. Table~\ref{tab:pareto_summary} contrasts the mean composite scores of Pareto-optimal and non-Pareto observations across the full dataset.
 
\begin{table}[!ht]
\centering
\caption{Composite scores by Pareto status across the full dataset.}
\label{tab:pareto_summary}
\begin{tabular}{lccc}
\toprule
Status & Risk & Flow & Smoothness \\
\midrule
Non-Pareto ($n = 23{,}330$) & $0.417 \pm 0.290$ & $0.412 \pm 0.298$ & $0.383 \pm 0.266$ \\
Pareto-optimal ($n = 14$)   & $0.865 \pm 0.099$ & $0.856 \pm 0.204$ & $0.904 \pm 0.096$ \\
\bottomrule
\end{tabular}
\end{table}

The smoothness dimension exhibits the largest gap between the general population (mean 0.383) and the Pareto frontier (mean 0.904), indicating that smooth longitudinal control is where most AVs fall furthest from optimality. Risk and flow show smaller but still substantial gaps (0.417 to 0.865 and 0.412 to 0.856, respectively). These gaps define the improvement potential that the RL agent is trained to close.
 
The 14 Pareto points span a meaningful range in each dimension: risk from 0.621 to 0.998, flow from 0.509 to 0.992, and smoothness from 0.743 to 1.000. This spread indicates that the frontier is not concentrated in one corner of the objective space but traces a genuine trade-off surface where gains in one dimension come at the expense of another.

Details on the Pareto spatial and situational coverage and contribution of both datasets are included in Appendix C. 

\subsubsection{Surface Geometry}
 
\begin{figure}[!ht]
    \centering
    \includegraphics[width=0.6\linewidth]{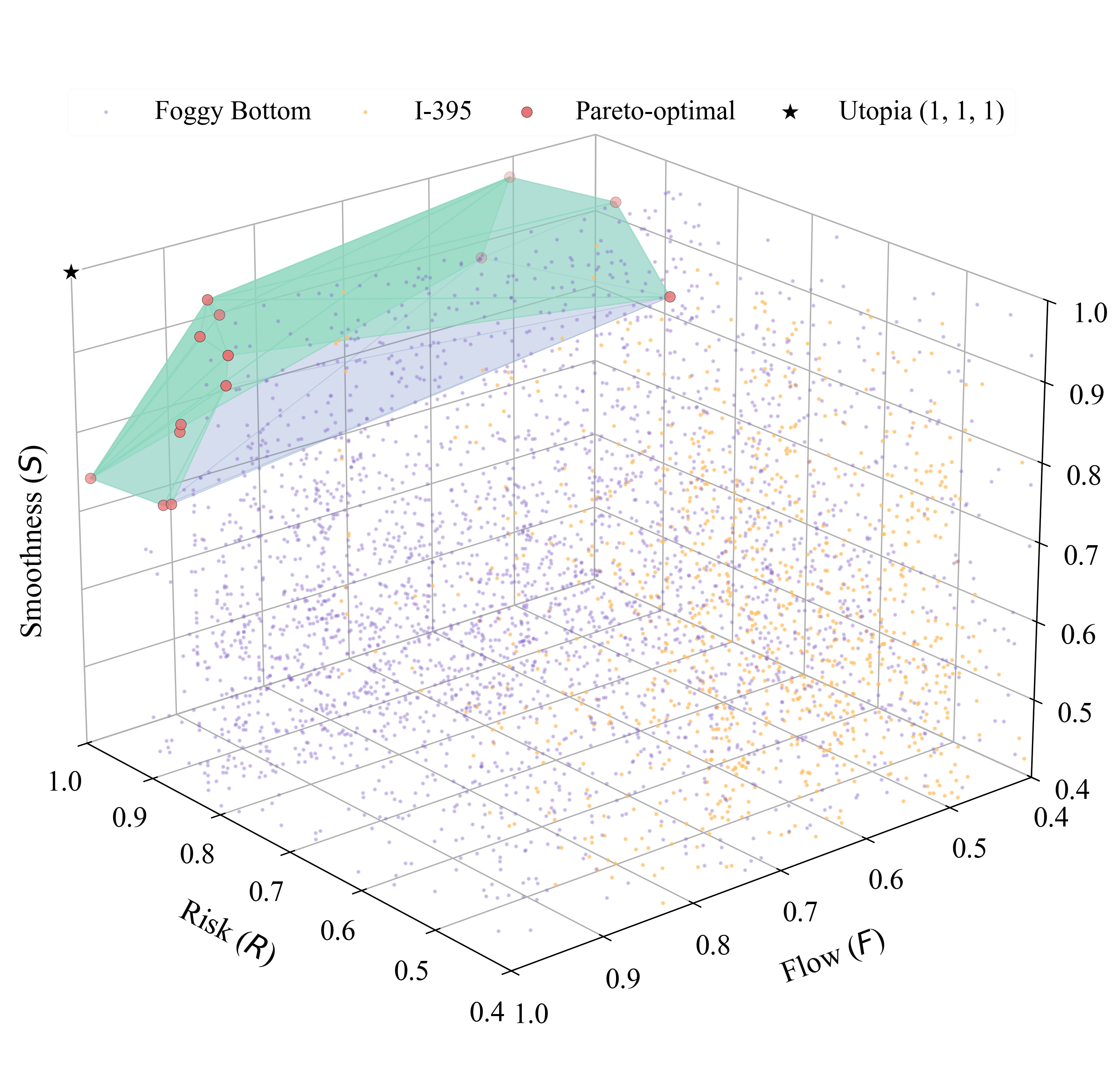}
    \caption{Empirical Pareto frontier in $(R, F, S)$ space. Coral points denote the 14 Pareto-optimal observations (all from Foggy Bottom). The triangulated surface shows the upper (green) and lower (blue) facets of the convex hull. Grey markers show non-Pareto Foggy Bottom observations; amber markers show I-395 observations, which cluster lower in the objective space but anchor the rank normalization that shapes frontier membership.}
    \label{fig:pareto}
\end{figure}

A convex hull fitted to the 14 Pareto points produced 20 triangular, of which 13 face the utopia direction $(1, 1, 1)$. These 13 upper triangular facets define the frontier against which the RL agent is scored during training. The hull is compact enough for real-time distance queries at every simulation timestep. Figure~\ref{fig:pareto} shows the full objective space, with the non-Pareto cloud differentiated by dataset to illustrate the distinct regions each facility type occupies.
 
\subsection{Training Convergence and Learned Policy}

\begin{figure}[!ht]
    \centering
    \includegraphics[width=\textwidth]{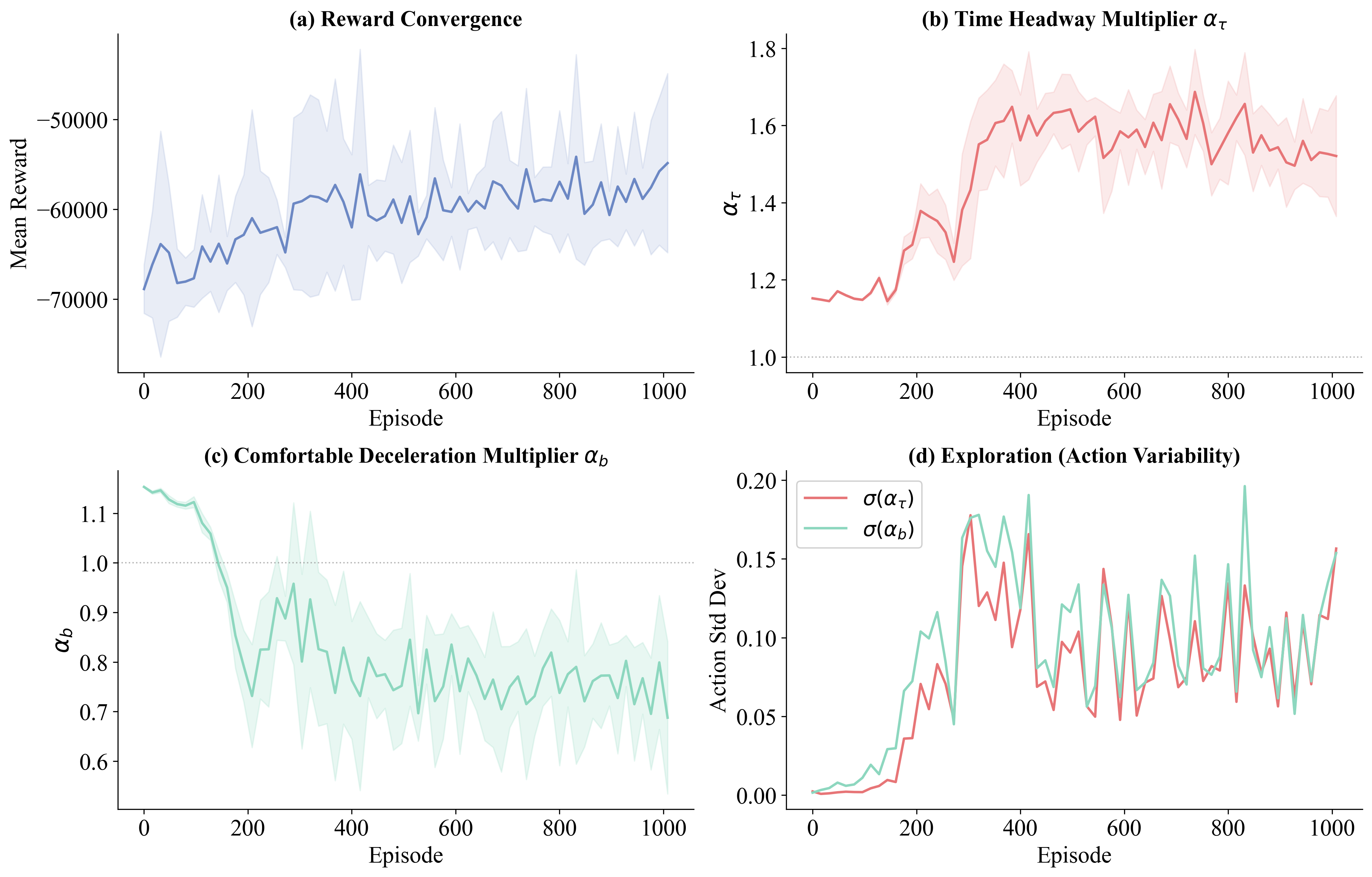}
    \caption{Training convergence over 64 batches. (a) Mean episode reward with $\pm 1$ standard deviation. (b, c) Mean modulation factors $\alpha_\tau$ and $\alpha_b$ with shaded variability bands. (d) Standard deviation of the two actions across episodes within each batch, reflecting the degree of context-dependent exploration.}
    \label{fig:convergence}
\end{figure}

Training was conducted over 1,024 episodes (64 batches of 16 parallel workers) on the training network described in Section~\ref{subsec:env}. Figure~\ref{fig:convergence} shows the evolution of cumulative reward,  modulation factors and exploration across training.

The agent's mean episode reward improved by 20.3\% from the initial to the final batch (Figure~\ref{fig:convergence}a). Both modulation factors began near their neutral values ($\alpha_\tau = \alpha_b = 1.0$) and diverged as the policy discovered advantageous strategies. The time headway multiplier $\alpha_\tau$ rose from 1.15 to a converged range of 1.50--1.65 (Figure~\ref{fig:convergence}b), while the comfortable deceleration multiplier $\alpha_b$ decreased from 1.15 to a converged range of 0.69--0.82 (Figure~\ref{fig:convergence}c). These are batch-level means across all AVs in each episode; the shaded bands indicate substantial within-batch variability, reflecting the policy's context-dependent nature rather than fixed parameter selection. The agent does not uniformly increase headway and reduce braking; it does so selectively based on the traffic state it observes at each timestep.

Action variability (Figure~\ref{fig:convergence}d) rose sharply during the steepest reward improvement (batches 10--20), then stabilized. By the final batches, the entropy coefficient $\lambda$ has decayed from 0.75 to 0.04, meaning the algorithm no longer encourages exploration. The variability that persists is therefore driven by the policy itself: different traffic states produce different actions, which is evidence of context-dependent behavior rather than residual exploration: the agent is encouraged to try diverse actions.

\subsubsection{Action Sensitivity to Driving Context}

\begin{figure}[!ht]
    \centering
    \includegraphics[width=\textwidth]{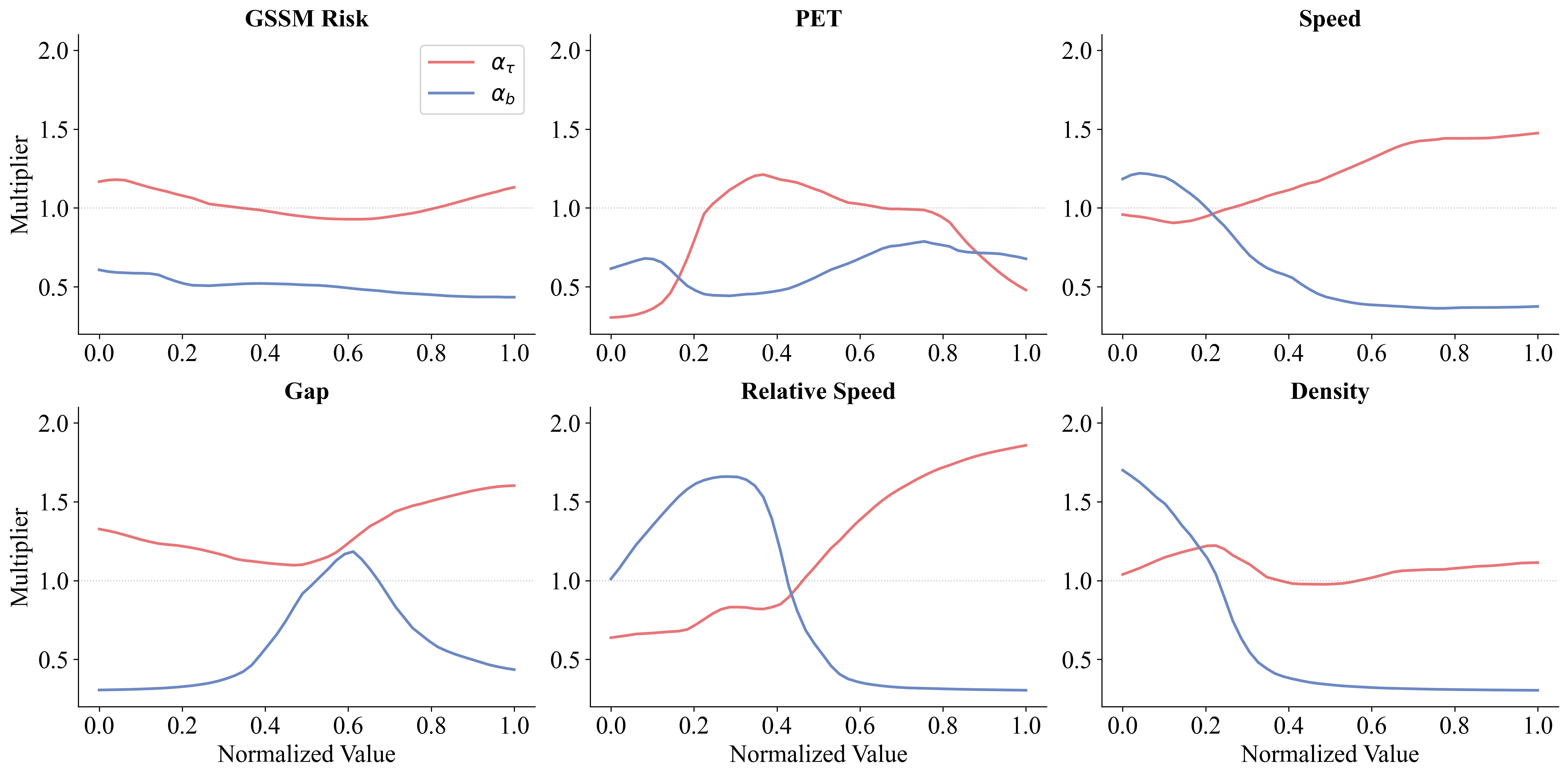}
    \caption{Sensitivity of the trained policy's modulation factors six state dimensions. Each panel sweeps one dimension from 0 (low) to 1 (high) while holding others at baseline values. Red: time headway multiplier $\alpha_\tau$. Blue: comfortable deceleration multiplier $\alpha_b$. Dashed line: baseline (no modulation).}
    \label{fig:sensitivity}
\end{figure}

To characterize what the trained policy learned, we evaluate the final actor network's response to six different state dimensions independently, sweeping one input from 0 to 1 while holding the remaining dimensions at representative baseline values (Figure~\ref{fig:sensitivity}).

The policy exhibits clear, interpretable responses to each driving context dimension. As GSSM risk increases, $\alpha_b$ decreases steadily from 0.60 to 0.45. At higher risk, the AV is already in a tight interaction, and braking hard would add jerk without meaningfully improving the spacing. $\alpha_\tau$ dips slightly at low-to-moderate risk before recovering at higher risk. At moderate risk, proximity is close enough to warrant tightening headway to maintain flow, but as risk escalates further, the cost of staying close outweighs the flow benefit.

For normalized gaps below 0.5, $\alpha_b$ rises steeply from 0.30 to 1.20 while $\alpha_\tau$ decreases from 1.30 to 1.10. With a short buffer, firm braking must be available to prevent the gap from closing further, and the reduced headway target keeps the IDM from overreacting to the small gap with unnecessary deceleration. Beyond 0.5, the gap is large enough that braking capacity is no longer urgent; $\alpha_b$ drops and $\alpha_\tau$ rises to 1.60, allowing the vehicle to cruise at a comfortable following distance.

Higher density produces the strongest $\alpha_b$ response of any dimension, dropping from 1.75 to 0.25 as density increases. $\alpha_\tau$ peaks briefly at low-to-moderate density before settling near baseline. The agent sharply reduces braking willingness in congested traffic, minimizing disturbance propagation to closely spaced followers. PET elicits a muted response: $\alpha_b$ remains consistently low regardless of temporal clearance, while $\alpha_\tau$ adjusts modestly without a clear directional trend, suggesting the policy treats PET as context rather than a primary control driver.

The response to relative speed reveals an instructive pattern. When the leader is pulling away, $\alpha_b$ rises modestly, keeping firm braking available while the gap trajectory is uncertain. As the AV becomes faster than its leader and the gap begins closing, $\alpha_b$ drops sharply while $\alpha_\tau$ increases. Instead of braking harder to manage a shrinking gap, the agent inflates the IDM's desired headway, causing the car-following model to decelerate earlier and more gradually on its own. The result is that closing risk is managed proactively through gap creation rather than reactively through hard braking.

These responses were not prescribed. The agent discovered them through interaction with the simulation, guided by proximity to the empirical Pareto frontier. The resulting policy reproduces qualitative driving intuitions, brake carefully when risk is high, increase margins at high speed, respond to closing gaps, without any of these control strategies being specified in the reward function. The reward measures proximity to the Pareto surface, not how to get there. The agent discovered the mapping from traffic states to control actions on its own.

\subsection{Evaluation on the Training Network}

\begin{figure}[!ht]
    \centering
    \includegraphics[width=0.6\textwidth]{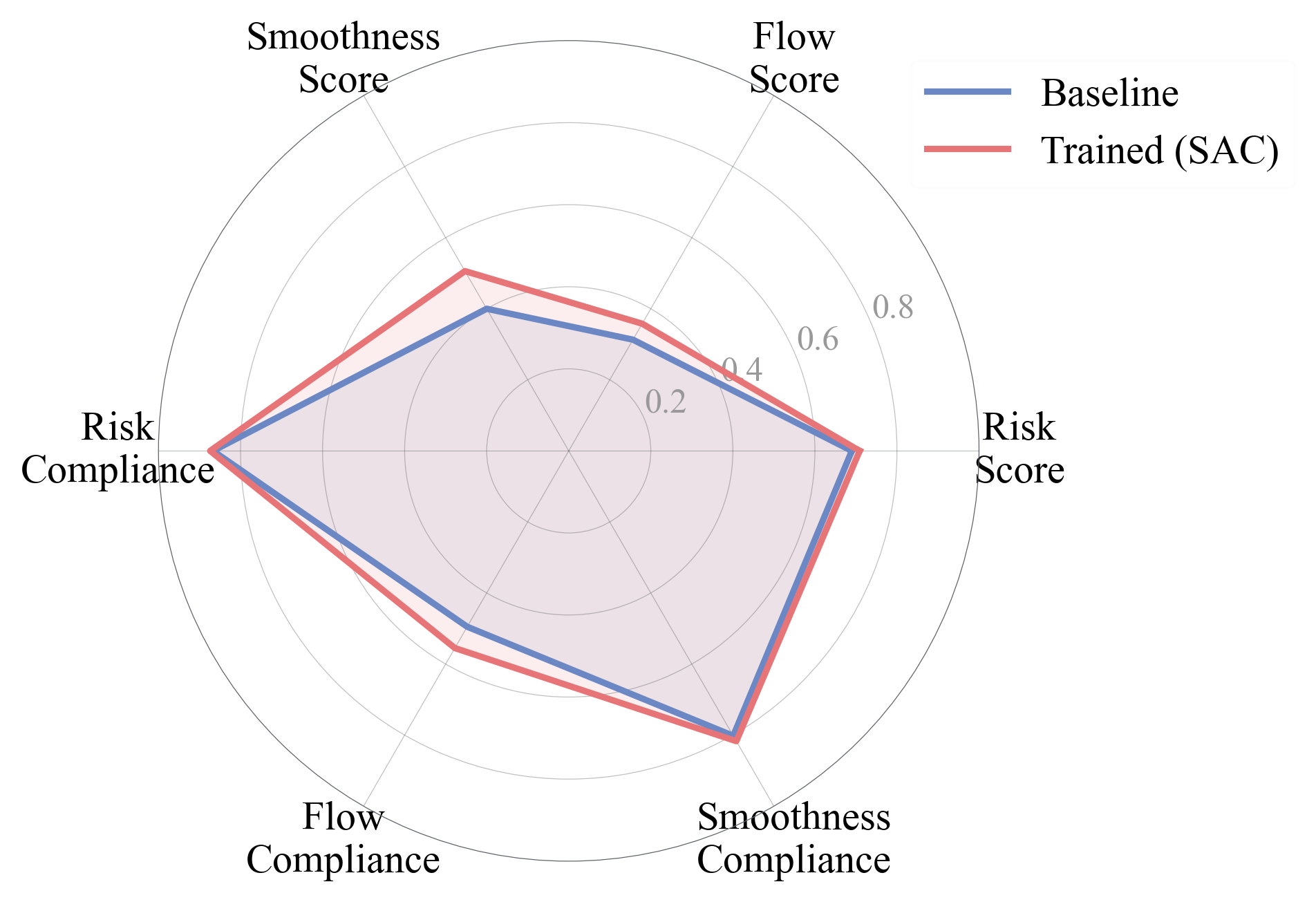}
    \caption{Behavioral alignment performance on the training network. The radar displays median dimension scores (Risk, Flow, Smoothness) and compliance rates (1 -- violation rate) for the baseline and trained (SAC) policies. Percentages indicate improvement from baseline. All differences significant at $p < 0.001$.}
    \label{fig:train_radar}
\end{figure}

The trained policy was evaluated against the baseline EAB-modulated IDM on the same training network, using identical random seeds, traffic demand, and HDV heterogeneity. The only difference is the presence or absence of the SAC modulation layer. Figure~\ref{fig:train_radar} summarizes the results across the three alignment dimensions.

All three dimension scores improved under the trained policy: risk from 0.690 to 0.709 (+2.7\%), flow from 0.313 to 0.358 (+14.3\%), and smoothness from 0.400 to 0.506 (+26.5\%). All differences were statistically significant (Mann-Whitney $U$, $p < 0.001$). Effect sizes (median difference divided by baseline standard deviation, denoted $\delta$) were largest for smoothness ($\delta = 0.41$) and flow ($\delta = 0.15$). Effect size for risk was modest ($\delta = 0.06$), consistent with the baseline's already strong risk performance leaving less room for improvement. Compliance rates, defined as one minus the violation rate, improved in all three dimensions, with the largest gain in flow (from 49.5\% to 55.5\%, $p < 0.001$).

\begin{figure}[!ht]
    \centering
    \includegraphics[width=0.9\textwidth]{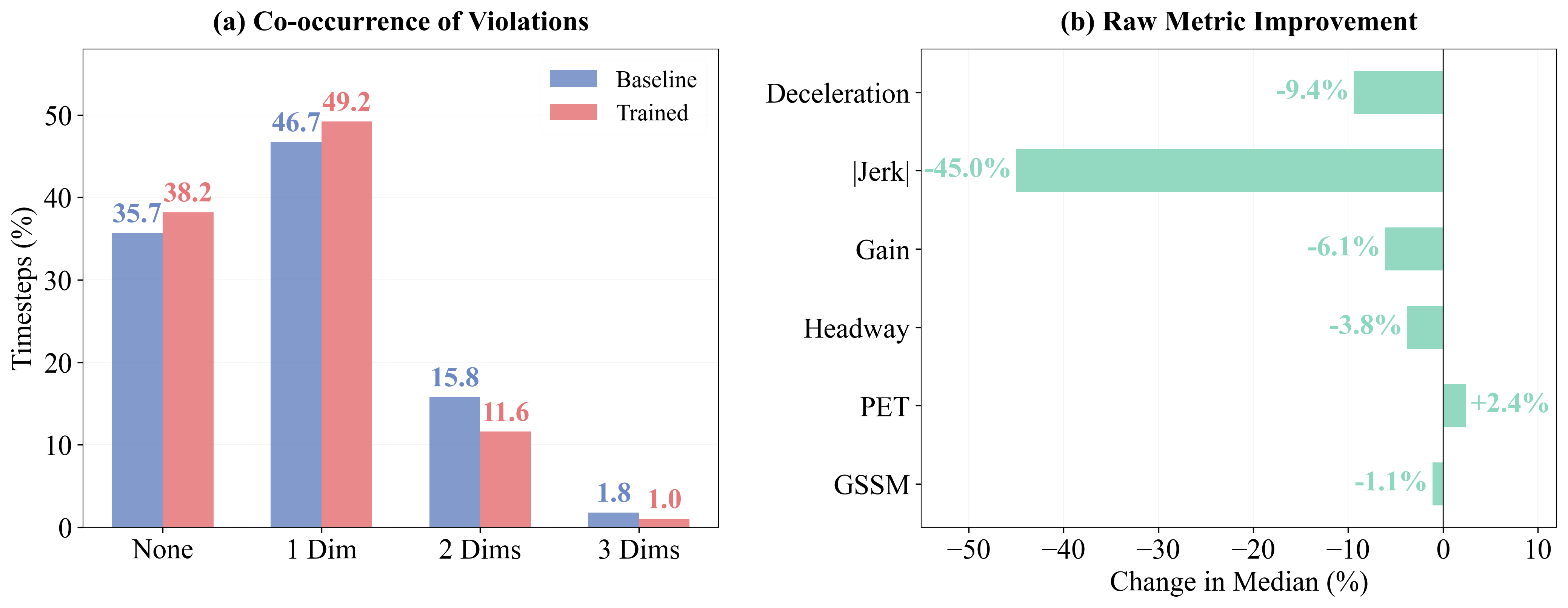}
    \caption{(a) Distribution of simultaneous violation counts. The trained policy shifts mass from multi-dimension violations toward single or no violations. (b) Change in median raw metric values. Green indicates improvement (lower risk, jerk, deceleration, headway, gain; higher PET).}
    \label{fig:train_bars}
\end{figure}

The co-occurrence of simultaneous violations declined substantially (Figure~\ref{fig:train_bars}a). Timesteps with two or more dimensions in violation dropped from 17.6\% to 12.6\% ($p < 0.001$). Among these, three-way violations fell from 1.8\% to 1.0\% ($p < 0.001$). The fraction of timesteps with no violations at all increased from 35.7\% to 38.2\%. The policy shifts mass from multi-dimension violations to single-dimension violations: timesteps that previously failed in two or more dimensions now fail in only one. Co-occurring violations are prioritized over single-dimension violations because they indicate a systemic failure in the driving behavior and a fundamentally compromised state (e.g, risky and erratic), whereas a single-dimension violation may represent a trade-off in favor of another dimension.

At the raw metric level (Figure~\ref{fig:train_bars}b), the most pronounced change was a 45\% reduction in median absolute jerk (from 1.076 to 0.592\,m/s$^3$), indicating substantially smoother longitudinal control. Deceleration intensity decreased by 9.4\%, string stability gain by 6.1\%, and headway by 3.8\%. Post-encroachment time increased by 2.4\% (higher values indicating safer temporal clearance). GSSM decreased slightly ($-1.1$\%), consistent with the baseline’s already strong risk performance, which left the least room for improvement among the three dimensions. 

\section{Beyond the Training Network}
\label{sec:transfer}

The results on the training network establish that the policy can improve behavioral alignment when operating in the environment it was trained on. The stronger and more consequential question is whether it can do so elsewhere. If the learned modulation is specific to the geometry, signal timing, and traffic patterns of the training network, the framework is a calibration tool. If it transfers, the framework demonstrates that the behavioral alignment objective and the kinematic state representation capture something general about how an AV should navigate trade-offs regardless of where it drives.

To test this, the trained actor network was deployed in deterministic mode on five unseen evaluation scenarios without retraining or adaptation. Each evaluation network was constructed independently from OpenStreetMap data using SUMO's network generation tools, representing a distinct facility type from the Highway Capacity Manual hierarchy. Within each network, AV fleets are channeled into predefined routes that isolate specific maneuvers: left turns, right turns with pedestrian yields, through movements, freeway mainline driving, on-ramp merging, and off-ramp diverging. Every scenario is run twice under identical conditions. In the baseline run, AVs follow the IDM with EAB heterogeneity and no modulation. In the evaluation run, the trained SAC actor observes the AV's kinematic state at each timestep and adjusts time headway and comfortable deceleration through the same smoothed modulation used during training. The two runs share the same random seed, traffic demand, and HDV parameter draws, isolating the effect of the learned policy from all other sources of variation.

\begin{figure}[!ht]
\centering
\includegraphics[width=\textwidth]{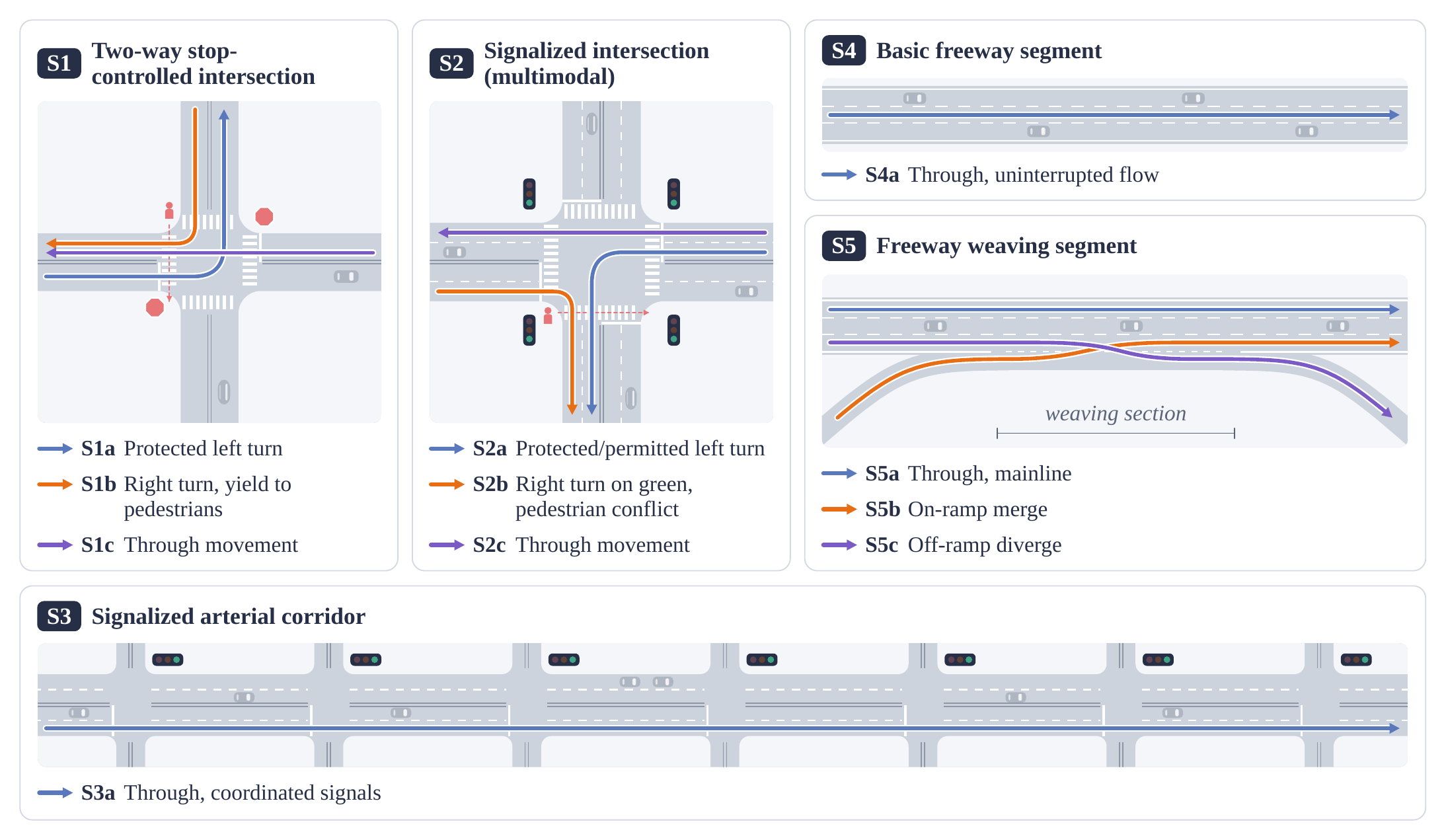}
\caption{Evaluation network layouts and sub-scenario routes. Arrows indicate the AV trajectory for each sub-scenario.}
\label{fig:scenario_networks}
\end{figure}

Figure~\ref{fig:scenario_networks} shows the five evaluation scenarios and the sub-scenario routes used to assess maneuver-specific performance.

\subsection{Scenario-Level Results}

Table~\ref{tab:scenario_results} summarize the performance of the trained policy against the baseline across all five scenarios. The policy improved all three dimension scores in four of five scenarios and reduced 2+ co-occurrence violations in all five.

\begin{table}[!ht]
\centering
\caption{Scenario-level evaluation results. All values are median score changes and co-occurrence rate changes relative to the baseline. All differences with the baseline are statistically significant ($p < 0.01$)}
\label{tab:scenario_results}
\begin{tabular}{l r r r r r}
\toprule
Scenario & $\Delta R$ & $\Delta F$ & $\Delta S$ & $\Delta$ 2+ Co-occ & $\Delta$ Reward \\
\midrule
S1: TWSC          & $+5.9\%$  & $+29.0\%$  & $+21.4\%$ & $-30.5\%$ & $+10.9\%$ \\
S2: Multimodal    & $+1.4\%$  & $+1.9\%$   & $+22.8\%$ & $-14.1\%$ & $+6.1\%$  \\
S3: Corridor      & $+2.0\%$  & $+3.2\%$   & $+13.5\%$ & $-9.8\%$  & $+3.7\%$  \\
S4: Freeway       & $+3.1\%$  & $+117.3\%$ & $-6.1\%$  & $-27.2\%$ & $+8.7\%$  \\
S5: Weaving       & $+1.5\%$  & $+61.9\%$  & $+15.6\%$ & $-13.9\%$ & $+5.2\%$  \\
\bottomrule
\end{tabular}
\end{table}

The strongest gains appeared on the TWSC intersection (S1), where the policy improved all three dimensions simultaneously and reduced 2+ co-occurrence by 30.5\%. The freeway scenarios (S4, S5) produced large flow gains (+117\% and +62\%) as the policy sharply increased headway ($\alpha_\tau = 1.65$) and raised braking capacity ($\alpha_b = 1.44$). The wider-gap and firmer-braking represent a qualitatively different strategy from the tighter modulation at signalized intersections. 

The one dimension that worsened, smoothness quality on the basic freeway segment ($-6.1\%$), reflects a deliberate trade-off: the policy increased available braking capacity ($\alpha_b = 1.44$) to maintain risk margins at freeway speeds, producing sharper deceleration events but reducing 2+ co-occurrence by 27\%. The signalized scenarios (S2, S3) showed more modest but consistently positive improvements across all dimensions. 


\subsection{Sub-Scenario Analysis}

\begin{figure}[!ht]
    \centering
    \includegraphics[width=\textwidth]{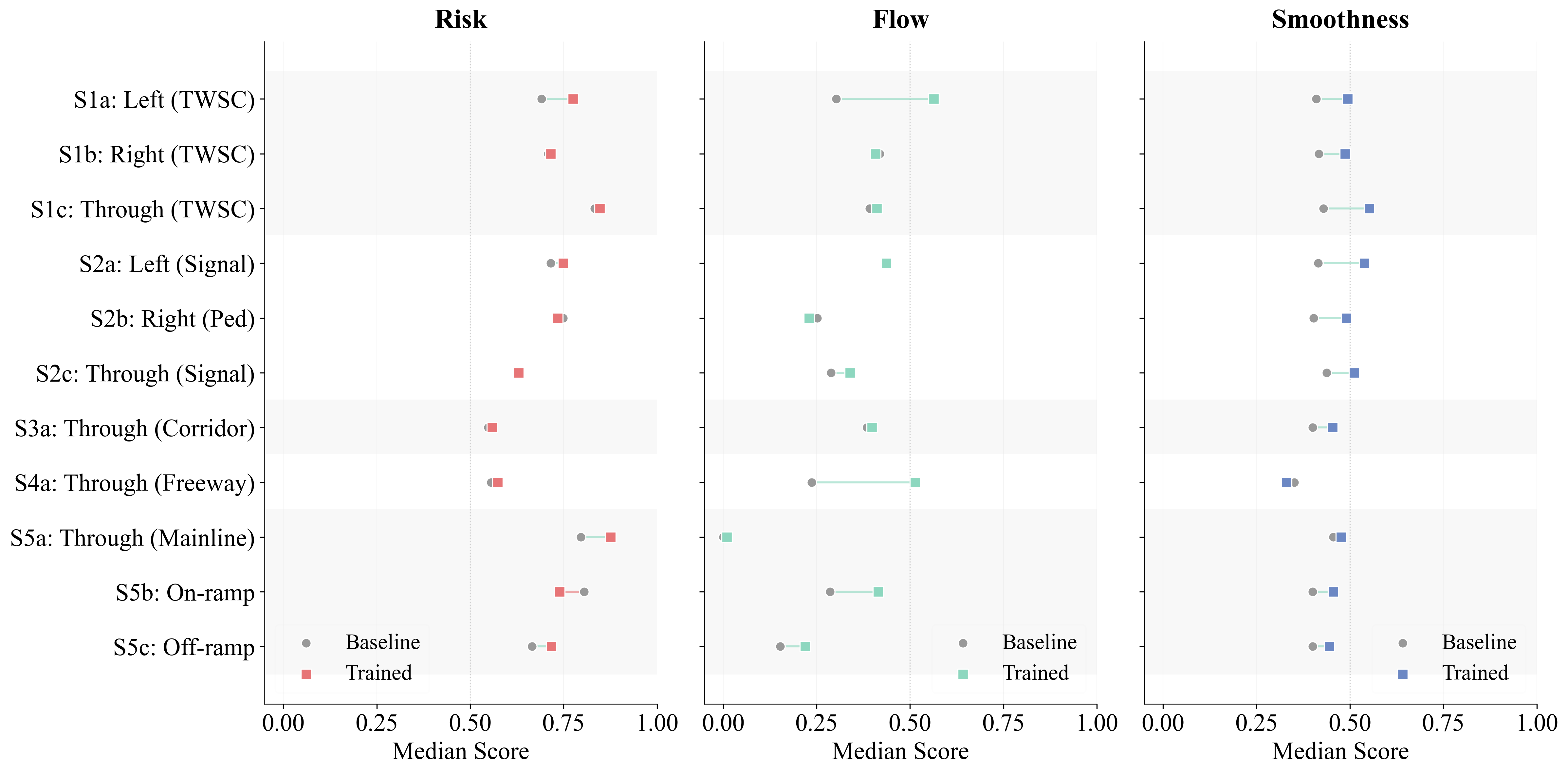}
    \caption{Per-sub-scenario median scores for baseline (circles) and trained policy (squares) across all three behavioral alignment dimensions. Connecting lines are green where the trained policy improved and red where it worsened.}
    \label{fig:scenario_dots}
\end{figure}

Figure~\ref{fig:scenario_dots} presents the per-sub-scenario breakdown. Several patterns are notable.

Left-turn maneuvers (S1a, S2a) showed the strongest improvements, with S1a producing a 14-percentage-point jump in flow (0.303 to 0.564) alongside risk and smoothness gains. 

Right turns with pedestrian conflict (S1b, S2b) showed the least improvement and, in S2b, slight regression in risk and flow scores. The agent controls headway and braking, not the yielding decision itself, so its car-following modulation has limited influence when behavior is governed by the geometry of right turns and pedestrian interactions.

Freeway sub-scenarios (S4, S5) produced large flow gains but revealed a trade-off: the basic freeway segment (S4a) improved risk and flow at a small cost to smoothness. In the weaving segment, all three dimensions improved, with performance varying by maneuver type (mainline, merge, diverge).

The signalized scenarios (S2, S3) showed consistent but more modest improvements across all dimensions and sub-scenarios.

\subsubsection{Context-Dependent Policy Behavior}

\begin{figure}[!ht]
    \centering
    \includegraphics[width=0.7\textwidth]{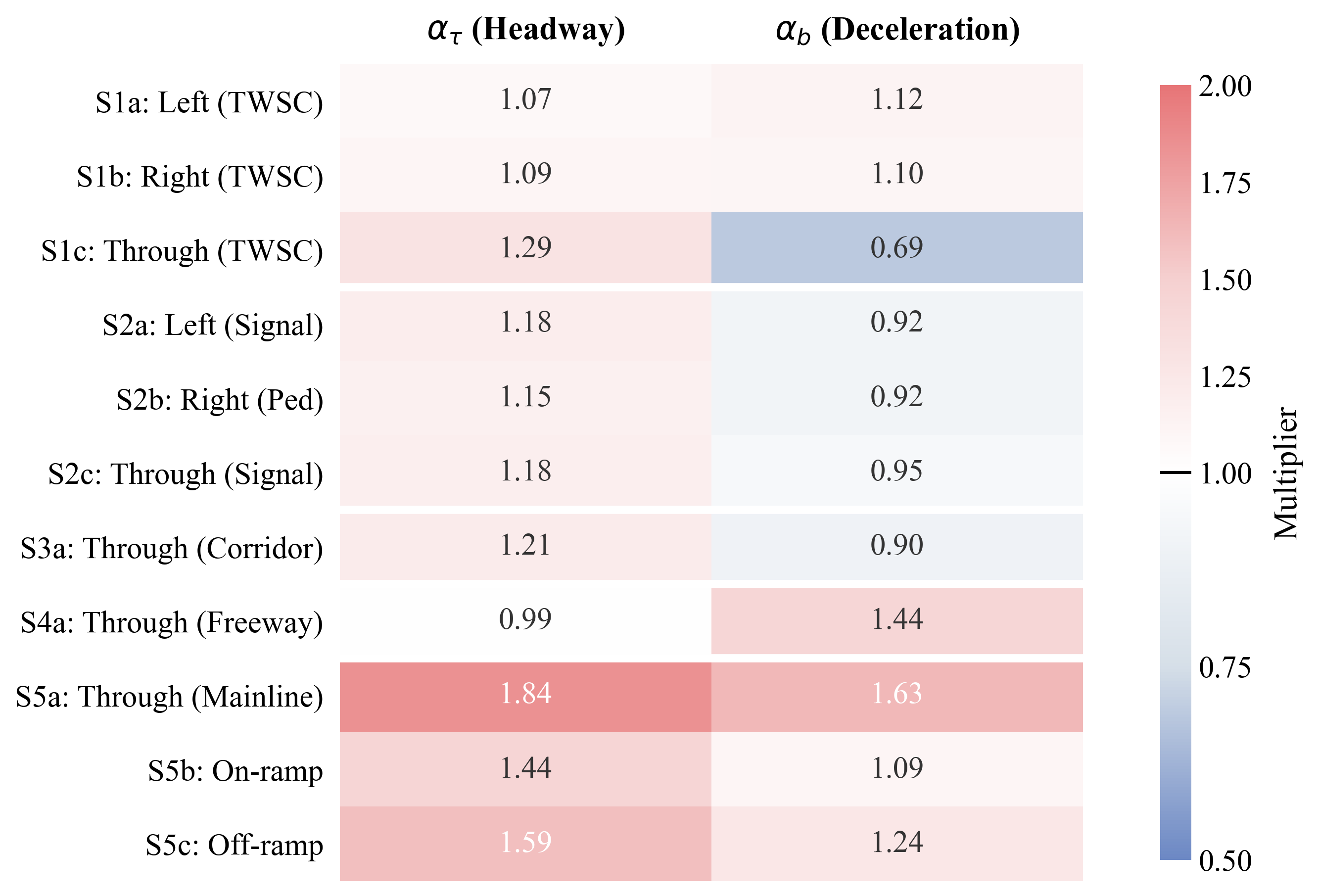}
    \caption{Mean applied modulation factors by sub-scenario. Blue indicates values below baseline (1.0); red indicates values above. The policy produces distinct behavioral strategies across urban, freeway, and weaving environments without retraining.}
    \label{fig:alpha_heatmap}
\end{figure}

Figure~\ref{fig:alpha_heatmap} displays the mean applied modulation factors across all 11 sub-scenarios. The pattern confirms that one trained policy produces distinct behavioral strategies depending on the driving context it encounters.

In urban intersection scenarios (S1--S3), the policy applies moderate headway increases ($\alpha_\tau$ between 1.07 and 1.29) and reduces braking intensity ($\alpha_b$ between 0.69 and 1.12). The emphasis is on smoother deceleration, which directly improves the smoothness dimension. At TWSC left turns (S1a), the moderate headway increase ($\alpha_\tau = 1.07$) and slightly firm braking ($\alpha_b = 1.12$) tightened car-following behavior during and after the turn, recovering the flow lost during gap acceptance while maintaining risk and smoothness.

On the basic freeway segment (S4a), the strategy inverts: headway is unchanged ($\alpha_\tau = 0.99$) while braking capacity increases substantially ($\alpha_b = 1.44$). The agent preserves normal headway to maintain throughput while keeping firm braking available for risk management, at a small cost to smoothness. 

The weaving segment (S5) produced the most differentiated response. The policy exhibited clearly defensive margins on the mainline through the weaving zone ($\alpha_\tau = 1.84$, $\alpha_b = 1.63$), relaxed gap management during on-ramp merging ($\alpha_\tau = 1.44$, $\alpha_b = 1.10$), and heavier deceleration during off-ramp diverging ($\alpha_\tau = 1.59$, $\alpha_b = 1.24$).

None of these strategies were specified in the reward function or demonstrated during training. They emerged from the interaction between a context-aware state representation and a reward signal that measures proximity to empirically grounded trade-offs.

\section{Conclusion, Limitations, and Future Work}

This paper proposed that behavioral trade-offs demonstrated by real vehicles in naturalistic traffic can be extracted, formalized as a Pareto surface, and used directly as a reward reference for learning. The contribution is a closed loop from field data to control: the Pareto surface derived from naturalistic trajectories defines the reward, the agent learns per-timestep modulation strategies that move toward it, and the formulation allows the learned policy to transfer to environments the surface was never built from.

The framework was applied to the TGSIM dataset, with real-time metric computation, quantile mapping to bridge naturalistic and simulated distributions, and a SAC agent modulating headway and comfortable deceleration on top of a heterogeneous IDM baseline. The trained policy improved all three behavioral alignment dimensions (risk, flow, and smoothness) on the training network while reducing violations and their co-occurrence across dimensions.

The strongest evidence came from zero-shot transfer. Deployed on five unseen scenarios without retraining, the policy improved in all five and produced qualitatively distinct strategies per context. These strategies were not programmed or demonstrated during training. They emerged from kinematic observables and a reward signal anchored in what real vehicles have shown is possible.

\subsection{Limitations and Future Work}

The empirical surface is only as representative as its source data. TGSIM contains 49 AVs across two sites, with unannotated safety-driver interventions and unknown internal control logic, so individual maneuvers cannot be attributed to automation with certainty. The framework requires only enough behavioral variation to reveal trade-offs across behavioral alignment dimensions. Therefore, richer naturalistic datasets, as they become available, would sharpen the frontier without changing the methodology.

The action space is restricted to two longitudinal parameters. Lateral control, lane changes, and yielding are outside the agent's reach, which the evaluation confirmed: right-turn scenarios with pedestrian conflicts showed minimal improvement because the governing behavior is the yielding decision, not car-following dynamics. Expanding the action space to these domains would broaden applicability.

The behavioral alignment metrics capture local behavioral quality relative to immediate neighbors, not network-level effects such as intersection delay or corridor throughput. Connecting the two through a hierarchical architecture, where a network controller sets behavioral alignment priorities and individual agents optimize toward them, is a natural next step.

Deployment requires validating the policy under noisy perception, sensor occlusion, and communication delays. The state representation relies on position-level variables to ease this transition, but demonstrating robustness to real-world measurement error remains a necessary step. Finally, replacing the heterogeneous IDM representation of surrounding traffic with more faithful driver models would change the interaction dynamics the policy encounters during training and the strategies it learns.

\section*{Acknowledgment}

This research is supported by National Artificial Intelligence Research Resource (NAIRR) Pilot through award NAIRR250132 and the National Science Foundation (award NSF-CMMI 2532262).The authors also acknowledge the University of Nebraska Holland Computing Center for providing computational resources that contributed to this research.


\clearpage

\bibliographystyle{elsarticle-harv}
\biboptions{authoryear}
\bibliography{references.bib}

@misc{fhwa2025tgsim,
  author       = {{Federal Highway Administration}},
  title        = {Third Generation Simulation Data (TGSIM) Foggy Bottom Trajectories},
  year         = {2025},
  month        = jan,
  url          = {https://catalog.data.gov/dataset/third-generation-simulation-data-tgsim-foggy-bottom-trajectories},
  note         = {U.S. Department of Transportation, published January 24, 2025}
}

@misc{fhwa2025tgsim_i395,
  author       = {{Federal Highway Administration}},
  title        = {Third Generation Simulation Data (TGSIM) I-395 Trajectories},
  year         = {2025},
  month        = jan,
  url          = {https://catalog.data.gov/dataset/third-generation-simulation-data-tgsim-i-395-trajectories},
  note         = {U.S. Department of Transportation, published January 24, 2025}
}

@article{kontar2021multi,
  title={On multi-class automated vehicles: Car-following behavior and its implications for traffic dynamics},
  author={Kontar, Wissam and Li, Tienan and Srivastava, Anupam and Zhou, Yang and Chen, Danjue and Ahn, Soyoung},
  journal={Transportation research part C: emerging technologies},
  volume={128},
  pages={103166},
  year={2021},
  publisher={Elsevier}
}

@article{Genser_2021,
   title={Ride comfort assessment for automated vehicles utilizing a road surface model and Monte Carlo simulations},
   volume={37},
   ISSN={1467-8667},
   url={http://dx.doi.org/10.1111/mice.12787},
   DOI={10.1111/mice.12787},
   number={10},
   journal={Computer-Aided Civil and Infrastructure Engineering},
   publisher={Wiley},
   author={Genser, Alexander and Spielhofer, Roland and Nitsche, Philippe and Kouvelas, Anastasios},
   year={2021},
   month=nov, pages={1316–1334} }

@article{FENG2017125,
title = {Can vehicle longitudinal jerk be used to identify aggressive drivers? An examination using naturalistic driving data},
journal = {Accident Analysis \& Prevention},
volume = {104},
pages = {125-136},
year = {2017},
issn = {0001-4575},
doi = {https://doi.org/10.1016/j.aap.2017.04.012},
url = {https://www.sciencedirect.com/science/article/pii/S0001457517301409},
author = {Fred Feng and Shan Bao and James R. Sayer and Carol Flannagan and Michael Manser and Robert Wunderlich}
}

@article{Moon01082008,
author = {Seungwuk Moon and Kyongsu Yi},
title = {Human driving data-based design of a vehicle adaptive cruise control algorithm},
journal = {Vehicle System Dynamics},
volume = {46},
number = {8},
pages = {661--690},
year = {2008},
publisher = {Taylor \& Francis},
doi = {10.1080/00423110701576130},


URL = { 
    
        https://doi.org/10.1080/00423110701576130
    
    

},
eprint = { 
    
        https://doi.org/10.1080/00423110701576130
    
    

}

}

@misc{bae2022selfdrivinglikehumandriver,
      title={Self-Driving like a Human driver instead of a Robocar: Personalized comfortable driving experience for autonomous vehicles}, 
      author={Il Bae and Jaeyoung Moon and Junekyo Jhung and Ho Suk and Taewoo Kim and Hyungbin Park and Jaekwang Cha and Jinhyuk Kim and Dohyun Kim and Shiho Kim},
      year={2022},
      eprint={2001.03908},
      archivePrefix={arXiv},
      primaryClass={eess.SY},
      url={https://arxiv.org/abs/2001.03908}, 
}

@ARTICLE{9069432,
  author={Qi, Weiwei and Wang, Wei and Shen, Bin and Wu, Jiabin},
  journal={IEEE Access}, 
  title={A Modified Post Encroachment Time Model of Urban Road Merging Area Based on Lane-Change Characteristics}, 
  year={2020},
  volume={8},
  number={},
  pages={72835-72846},
  doi={10.1109/ACCESS.2020.2987959}}

@INPROCEEDINGS{10580383,
  author={Zhang, Dongbing and Zhang, Zihui and Li, Yanqiang and Wang, Yong and Zhang, Wei and Zhu, Yunhai},
  booktitle={2024 27th International Conference on Computer Supported Cooperative Work in Design (CSCWD)}, 
  title={An NSGA-II-based multi-objective trajectory planning method for autonomous driving}, 
  year={2024},
  volume={},
  number={},
  pages={2140-2146},
  doi={10.1109/CSCWD61410.2024.10580383}}

@article{ELAYAN2026105782,
title = {Can Automated vehicles have it all? A consensus framework for diagnosing behavioral trade-offs in mixed traffic},
journal = {Transportation Research Part C: Emerging Technologies},
volume = {190},
pages = {105782},
year = {2026},
issn = {0968-090X},
doi = {https://doi.org/10.1016/j.trc.2026.105782},
url = {https://www.sciencedirect.com/science/article/pii/S0968090X26002706},
author = {Mohammad Elayan and Wissam Kontar},
}

@article{T_Z_Ma_2019,
 DOI = {10.1088/1757-899X/563/5/052078},
 URL = {https://ui.adsabs.harvard.edu/abs/2019MS&E..563e2078M/abstract},
 author = {T Z Ma and H Chen and K Li and M Peng},
 issue = {5},
 pages = {052078},
 publication_type = {article},
 publisher = {IOP Publishing},
 title = {Multi-objective optimization intelligent path planning for autonomous driving},
 volume = {563},
 year = {2019}
}

@INPROCEEDINGS{10451760,
  author={Zhang, Lanyong and Chuai, Tianyu},
  booktitle={2023 China Automation Congress (CAC)}, 
  title={Model Predictive Control Based on Multi-Objective Optimization in Multiple Scenarios}, 
  year={2023},
  volume={},
  number={},
  pages={7994-7999},
  doi={10.1109/CAC59555.2023.10451760}}

@article{Ejalonibu_2025,
 DOI = {10.30574/ijsra.2025.16.3.2627},
 author = {Adewale Kamalideen Ejalonibu},
 journal = {International Journal of Science and Research Archive},
 publication_type = {article},
 title = {Quantum Enhanced Multi-Objective Optimization with Artificial Intelligence for Autonomous Vehicle control},
 year = {2025}
}

@ARTICLE{8752412,
  author={Grigorescu, Sorin Mihai and Trasnea, Bogdan and Marina, Liviu and Vasilcoi, Andrei and Cocias, Tiberiu},
  journal={IEEE Robotics and Automation Letters}, 
  title={NeuroTrajectory: A Neuroevolutionary Approach to Local State Trajectory Learning for Autonomous Vehicles}, 
  year={2019},
  volume={4},
  number={4},
  pages={3441-3448},
  doi={10.1109/LRA.2019.2926224}}

@INPROCEEDINGS{9564464,
  author={Wang, Tinghan and Luo, Yugong and Liu, Jinxin and Li, Keqiang},
  booktitle={2021 IEEE International Intelligent Transportation Systems Conference (ITSC)}, 
  title={Multi-Objective End-to-End Self-Driving Based on Pareto-Optimal Actor-Critic Approach}, 
  year={2021},
  volume={},
  number={},
  pages={473-478},
  doi={10.1109/ITSC48978.2021.9564464}}

@misc{jiao2025evadrive,
      title={EvaDrive: Evolutionary Adversarial Policy Optimization for End-to-End Autonomous Driving}, 
      author={Siwen Jiao and Kangan Qian and Hao Ye and Yang Zhong and Ziang Luo and Sicong Jiang and Zilin Huang and Yangyi Fang and Jinyu Miao and Zheng Fu and Yunlong Wang and Kun Jiang and Diange Yang and Rui Fan and Baoyun Peng},
      year={2025},
      eprint={2508.09158},
      archivePrefix={arXiv},
      primaryClass={cs.LG},
      url={https://arxiv.org/abs/2508.09158}, 
}

@misc{li2025exactparetomdps,
      title={How to Find the Exact Pareto Front for Multi-Objective MDPs?}, 
      author={Yining Li and Peizhong Ju and Ness B. Shroff},
      year={2025},
      eprint={2410.15557},
      archivePrefix={arXiv},
      primaryClass={cs.LG},
      url={https://arxiv.org/abs/2410.15557}, 
}

@article{Yeung_2023,
 DOI = {10.4236/am.2023.141004},
 URL = {https://doi.org/10.4236/am.2023.141004},
 author = {David W. K. Yeung and Yingxuan Zhang},
 issue = {01},
 journal = {Applied mathematics},
 pages = {57 - 81},
 publication_type = {article},
 title = {Bi-Objective Optimization: A Pareto Method with Analytical Solutions},
 volume = {14},
 year = {2023}
}

@ARTICLE{10528252,
  author={Li, Guopeng and Li, Zirui and Knoop, Victor Lambert and Lint, J.W.C. van},
  journal={IEEE Transactions on Intelligent Transportation Systems}, 
  title={How Far Ahead Should Autonomous Vehicles Start Resolving Predicted Conflicts? Exploring Uncertainty-Based Safety-Efficiency Trade-Off}, 
  year={2024},
  volume={25},
  number={10},
  pages={14183-14195},
  doi={10.1109/TITS.2024.3393641}}

@article{Edouard_Leurent_2020,
 URL = {https://hal.inria.fr/tel-03035705},
 author = {Edouard Leurent},
 publication_type = {article},
 publisher = {Université de Lille},
 title = {Safe and Efficient Reinforcement Learning for Behavioural Planning in Autonomous Driving},
 year = {2020}
}

@INPROCEEDINGS{9603659,
  author={Grobelna, Marta and Zacchi, João-Vitor and Schleiß, Philipp and Burton, Simon},
  booktitle={2021 17th European Dependable Computing Conference (EDCC)}, 
  title={Dynamic Risk Management for Safely Automating Connected Driving Maneuvers}, 
  year={2021},
  volume={},
  number={},
  pages={9-16},
  doi={10.1109/EDCC53658.2021.00009}}

@article{Karbasi_2024,
 DOI = {10.1155/2024/3835831},
 author = {Amir Hossein Karbasi and Nan Zheng and Steve O’Hern},
 journal = {Journal of Advanced Transportation},
 pages = {1 - 21},
 publication_type = {article},
 publisher = {Hindawi Publishing Corporation},
 title = {Investigating the Impact of Automated Vehicles on the Safety and Operation of Low-Speed Urban Networks},
 volume = {2024},
 year = {2024}
}

@Article{wevj16090544,
AUTHOR = {Wang, Zhenhua and Wu, Zheng and Hu, Shiguang and Yuan, Fujiang and Yang, Junye},
TITLE = {Game-Aware MPC-DDP for Mixed Traffic: Safe, Efficient, and Comfortable Interactive Driving},
JOURNAL = {World Electric Vehicle Journal},
VOLUME = {16},
YEAR = {2025},
NUMBER = {9},
ARTICLE-NUMBER = {544},
URL = {https://www.mdpi.com/2032-6653/16/9/544},
ISSN = {2032-6653},
DOI = {10.3390/wevj16090544}
}

@Article{machines12120861,
AUTHOR = {Tayab, Abu and Li, Yanwen and Syed, Ahmad},
TITLE = {Reinforcement Learning-Based Approach to Reduce Velocity Error in Car-Following for Autonomous Connected Vehicles},
JOURNAL = {Machines},
VOLUME = {12},
YEAR = {2024},
NUMBER = {12},
ARTICLE-NUMBER = {861},
URL = {https://www.mdpi.com/2075-1702/12/12/861},
ISSN = {2075-1702},
DOI = {10.3390/machines12120861}
}

@ARTICLE{10988655,
  author={Han, Xu and Chen, Xianda and Zhu, Meixin and Cai, Pinlong and Zhou, Jianshan and Chu, Xiaowen},
  journal={IEEE Transactions on Vehicular Technology}, 
  title={EnsembleFollower: A Hybrid Car-Following Framework Based on Hierarchical Planning and Reinforcement Learning}, 
  year={2025},
  volume={74},
  number={9},
  pages={13553-13567},
  doi={10.1109/TVT.2025.3565197}}

@article{HART2024104486,
title = {Towards robust car-following based on deep reinforcement learning},
journal = {Transportation Research Part C: Emerging Technologies},
volume = {159},
pages = {104486},
year = {2024},
issn = {0968-090X},
doi = {https://doi.org/10.1016/j.trc.2024.104486},
url = {https://www.sciencedirect.com/science/article/pii/S0968090X2400007X},
author = {Fabian Hart and Ostap Okhrin and Martin Treiber}
}

@INPROCEEDINGS{10920014,
  author={Zhong, Hui and Chen, Xianda and Tiu, PakHin and Lu, Hongliang and Zhu, Meixin},
  booktitle={2024 IEEE 27th International Conference on Intelligent Transportation Systems (ITSC)}, 
  title={EcoFollower: An Environment-Friendly Car Following Model Considering Fuel Consumption}, 
  year={2024},
  volume={},
  number={},
  pages={843-848},
  doi={10.1109/ITSC58415.2024.10920014}}

@INPROCEEDINGS{11091188,
  author={Zhan, Yinxiao and Liu, Xiao and Li, Zhaoyang and Liang, Jun},
  booktitle={2025 37th Chinese Control and Decision Conference (CCDC)}, 
  title={Autonomous Car-Following via Reinforcement Learning with Style-Specific Reward Design}, 
  year={2025},
  volume={},
  number={},
  pages={297-304},
  doi={10.1109/CCDC65474.2025.11091188}}

@INPROCEEDINGS{9981831,
  author={Zhang, Linrui and Yan, Zichen and Shen, Li and Li, Shoujie and Wang, Xueqian and Tao, Dacheng},
  booktitle={2022 IEEE/RSJ International Conference on Intelligent Robots and Systems (IROS)}, 
  title={Safety Correction from Baseline: Towards the Risk-aware Policy in Robotics via Dual-agent Reinforcement Learning}, 
  year={2022},
  volume={},
  number={},
  pages={9027-9033},
  doi={10.1109/IROS47612.2022.9981831}}

@misc{zhang2022,
      title={Safe Reinforcement Learning with Contrastive Risk Prediction}, 
      author={Hanping Zhang and Yuhong Guo},
      year={2022},
      eprint={2209.09648},
      archivePrefix={arXiv},
      primaryClass={cs.AI},
      url={https://arxiv.org/abs/2209.09648}, 
}

@misc{jeddi2021,
      title={Lyapunov-based uncertainty-aware safe reinforcement learning}, 
      author={Ashkan B. Jeddi and Nariman L. Dehghani and Abdollah Shafieezadeh},
      year={2021},
      eprint={2107.13944},
      archivePrefix={arXiv},
      primaryClass={cs.LG},
      url={https://arxiv.org/abs/2107.13944}, 
}

@article{Babak_Esmaeili_2025,
 DOI = {10.1002/asjc.3800},
 author = {Babak Esmaeili and Nariman Niknejad and Hamidreza Modares},
 journal = {Asian Journal of Control},
 publication_type = {article},
 publisher = {Wiley},
 title = {Risk‐aware safe reinforcement learning for control of stochastic linear systems},
 year = {2025}
}

@ARTICLE{9826385,
  author={Crosato, Luca and Shum, Hubert P. H. and Ho, Edmond S. L. and Wei, Chongfeng},
  journal={IEEE Transactions on Intelligent Vehicles}, 
  title={Interaction-Aware Decision-Making for Automated Vehicles Using Social Value Orientation}, 
  year={2023},
  volume={8},
  number={2},
  pages={1339-1349},
  doi={10.1109/TIV.2022.3189836}}

@ARTICLE{10494558,
  author={Liu, Jiaqi and Qi, Xiao and Hang, Peng and Sun, Jian},
  journal={IEEE Transactions on Vehicular Technology}, 
  title={Enhancing Social Decision-Making of Autonomous Vehicles: A Mixed-Strategy Game Approach With Interaction Orientation Identification}, 
  year={2024},
  volume={73},
  number={9},
  pages={12385-12398},
  doi={10.1109/TVT.2024.3385750}}

@ARTICLE{10292587,
  author={Valiente, Rodolfo and Razzaghpour, Mahdi and Toghi, Behrad and Shah, Ghayoor and Fallah, Yaser P.},
  journal={IEEE Transactions on Intelligent Transportation Systems}, 
  title={Prediction-Aware and Reinforcement Learning-Based Altruistic Cooperative Driving}, 
  year={2024},
  volume={25},
  number={3},
  pages={2450-2465},
  doi={10.1109/TITS.2023.3323440}}

@ARTICLE{9271859,
  author={Hang, Peng and Lv, Chen and Huang, Chao and Cai, Jiacheng and Hu, Zhongxu and Xing, Yang},
  journal={IEEE Transactions on Vehicular Technology}, 
  title={An Integrated Framework of Decision Making and Motion Planning for Autonomous Vehicles Considering Social Behaviors}, 
  year={2020},
  volume={69},
  number={12},
  pages={14458-14469},
  doi={10.1109/TVT.2020.3040398}}

@article{Vinitsky2023Optimizing,
  author       = {Vinitsky, Eugene A. and Lichtlé, Nathan and Parvate, Kanaad and Bayen, Alexandre M.},
  title        = {Optimizing Mixed Autonomy Traffic Flow with Decentralized Autonomous Vehicles and Multi-Agent Reinforcement Learning},
  journal      = {ACM Transactions on Cyber-Physical Systems},
  volume       = {7},
  number       = {2},
  articleNo    = {13},
  pages        = {1--22},
  year         = {2023},
  doi          = {10.1145/3582576},
  url          = {https://doi.org/10.1145/3582576}
}

@INPROCEEDINGS{10421828,
  author={Lichtlé, Nathan and Jang, Kathy and Shah, Adit and Vinitsky, Eugene and Lee, Jonathan W. and Bayen, Alexandre M.},
  booktitle={2023 IEEE 26th International Conference on Intelligent Transportation Systems (ITSC)}, 
  title={Traffic Smoothing Controllers for Autonomous Vehicles Using Deep Reinforcement Learning and Real-World Trajectory Data}, 
  year={2023},
  volume={},
  number={},
  pages={4346-4351},
  doi={10.1109/ITSC57777.2023.10421828}}

@misc{kazemkhani2025,
      title={GPUDrive: Data-driven, multi-agent driving simulation at 1 million FPS}, 
      author={Saman Kazemkhani and Aarav Pandya and Daphne Cornelisse and Brennan Shacklett and Eugene Vinitsky},
      year={2025},
      eprint={2408.01584},
      archivePrefix={arXiv},
      primaryClass={cs.AI},
      url={https://arxiv.org/abs/2408.01584}, 
}

@ARTICLE{10078438,
  author={Hu, Xiangwang and Zheng, Zuduo and Chen, Danjue and Sun, Jian},
  journal={IEEE Transactions on Intelligent Transportation Systems}, 
  title={Autonomous Vehicle’s Impact on Traffic: Empirical Evidence From Waymo Open Dataset and Implications From Modelling}, 
  year={2023},
  volume={24},
  number={6},
  pages={6711-6724},
  doi={10.1109/TITS.2023.3258145}}

@article{Schrader2024, 
title={Calibrating Car-Following Models Using SUMO-in-the-Loop and Vehicle Trajectories From Roadside Radar: Calibrating CF Model Parameters}, 
volume={5}, 
url={https://www.tib-op.org/ojs/index.php/scp/article/view/1127}, 
DOI={10.52825/scp.v5i.1127},
journal={SUMO Conference Proceedings}, 
author={Schrader, Maxwell and Karnik, Arya and Hainen, Alexander and Bittle, Joshua}, 
year={2024}, 
month={Jul.}, 
pages={209–233} }

@article{ZHONG2024104667,
title = {Understanding heterogeneity of automated vehicles and its traffic-level impact: A stochastic behavioral perspective},
journal = {Transportation Research Part C: Emerging Technologies},
volume = {164},
pages = {104667},
year = {2024},
issn = {0968-090X},
doi = {https://doi.org/10.1016/j.trc.2024.104667},
url = {https://www.sciencedirect.com/science/article/pii/S0968090X24001888},
author = {Xinzhi Zhong and Yang Zhou and Soyoung Ahn and Danjue Chen}
}

@misc{haarnoja2019,
      title={Soft Actor-Critic Algorithms and Applications}, 
      author={Tuomas Haarnoja and Aurick Zhou and Kristian Hartikainen and George Tucker and Sehoon Ha and Jie Tan and Vikash Kumar and Henry Zhu and Abhishek Gupta and Pieter Abbeel and Sergey Levine},
      year={2019},
      eprint={1812.05905},
      archivePrefix={arXiv},
      primaryClass={cs.LG},
      url={https://arxiv.org/abs/1812.05905}, 
}

@misc{haarnoja2018,
      title={Soft Actor-Critic: Off-Policy Maximum Entropy Deep Reinforcement Learning with a Stochastic Actor}, 
      author={Tuomas Haarnoja and Aurick Zhou and Pieter Abbeel and Sergey Levine},
      year={2018},
      eprint={1801.01290},
      archivePrefix={arXiv},
      primaryClass={cs.LG},
      url={https://arxiv.org/abs/1801.01290}, 
}

@article{jiao2026learning,
  title={Learning collision risk proactively from naturalistic driving data at scale},
  author={Jiao, Yiru and Calvert, Simeon C and van Cranenburgh, Sander and van Lint, Hans},
  journal={Nature Machine Intelligence},
  volume={8},
  number={3},
  pages={337--350},
  year={2026},
  publisher={Nature Publishing Group UK London}
}

@INPROCEEDINGS{bensassi2025,
  author={Bensassi, Karima and Jarou, Tarik and Abdouni, Jawad and Amkrane, Mohamed and Id-Ouakrim, Oumaima and Abarkan, Mustapha},
  booktitle={2025 International Conference on Electrical Systems \& Automation (ICESA)}, 
  title={Control Strategies for Autonomous Vehicles: A Comparative Review of Classical and Intelligent Methods}, 
  year={2025},
  volume={},
  number={},
  pages={1-6},
  doi={10.1109/ICESA66763.2025.11281170}}

@Article{czechowski2025,
AUTHOR = {Czechowski, Piotr and Kawa, Bartosz and Sakhai, Mustafa and Wielgosz, Maciej},
TITLE = {Deep Reinforcement and IL for Autonomous Driving: A Review in the CARLA Simulation Environment},
JOURNAL = {Applied Sciences},
VOLUME = {15},
YEAR = {2025},
NUMBER = {16},
ARTICLE-NUMBER = {8972},
URL = {https://www.mdpi.com/2076-3417/15/16/8972},
ISSN = {2076-3417},
DOI = {10.3390/app15168972}
}

@article{treiber2000idm,
  title = {Congested traffic states in empirical observations and microscopic simulations},
  author = {Treiber, Martin and Hennecke, Ansgar and Helbing, Dirk},
  journal = {Phys. Rev. E},
  volume = {62},
  issue = {2},
  pages = {1805--1824},
  numpages = {0},
  year = {2000},
  month = {Aug},
  publisher = {American Physical Society},
  doi = {10.1103/PhysRevE.62.1805},
  url = {https://link.aps.org/doi/10.1103/PhysRevE.62.1805}
}

@article{Li2022TRB,
title = {Trade-off between safety, mobility and stability in automated vehicle following control: An analytical method},
journal = {Transportation Research Part B: Methodological},
volume = {166},
pages = {1-18},
year = {2022},
issn = {0191-2615},
doi = {https://doi.org/10.1016/j.trb.2022.09.003},
url = {https://www.sciencedirect.com/science/article/pii/S0191261522001461},
author = {Xiaopeng Li}
}

\clearpage
\appendix
\renewcommand{\thesection}{A}
\setcounter{figure}{0}
\setcounter{table}{0}
\renewcommand{\thefigure}{A\arabic{figure}}
\renewcommand{\thetable}{A\arabic{table}}

\section*{Appendix A. GSSM Features}
\label{app:simulation}

Table~\ref{tab:gssm_features} lists the 18 features computed for each AV-agent pair at every timestep. All variables are derived from instantaneous positions and velocities within a speed-dependent detection range (three-second travel distance, clipped to $[20, 150]$\,m). 

\begin{table}[h!]
\centering
\caption{GSSM feature vector: 18 kinematic and positional variables computed per AV-agent pair at each timestep.}
\label{tab:gssm_features}
\begin{tabular}{clll}
\toprule
\# & Feature & Group & Definition \\
\midrule
1  & $\rho_{ij}$          & Motion    & Lateral offset in the relative velocity frame \\
2  & Relative speed       & Motion    & Speed difference between AV and agent \\
3  & Agent speed          & Motion    & Absolute speed of the surrounding agent \\
4  & Agent acceleration   & Motion    & Longitudinal acceleration of the agent \\
5  & AV speed             & Motion    & Absolute speed of the subject AV \\
6  & AV acceleration      & Motion    & Longitudinal acceleration of the AV \\
7  & Speed ratio          & Motion    & Agent speed divided by AV speed \\
8  & Proximity rank       & Proximity & Distance rank among nearby agents, clipped to $[1,10]$ \\
9  & Dynamic density      & Proximity & Count of agents within the detection range \\
10 & Absolute lateral offset & Proximity & Lateral distance from AV heading axis \\
11 & Bearing angle        & Proximity & Angle from AV heading to agent position \\
12 & Heading alignment    & Heading   & Cosine similarity of AV and agent velocity vectors \\
13 & Same-lane indicator  & Heading   & Binary; lateral offset $<2$\,m and heading alignment $>0.7$ \\
14 & Speed entropy        & Entropy   & Shannon entropy of speeds within the detection range \\
15 & Direction entropy    & Entropy   & Shannon entropy of headings within the detection range \\
16 & Is VRU               & Type      & Binary; agent is a pedestrian, cyclist, or scooter \\
17 & VRU present          & Type      & Binary; any VRU within the detection range \\
18 & Is heavy vehicle     & Type      & Binary; agent is a bus or truck \\
\bottomrule
\end{tabular}
\end{table}

\clearpage
\appendix
\renewcommand{\thesection}{B}
\setcounter{figure}{0}
\setcounter{table}{0}
\renewcommand{\thefigure}{C\arabic{figure}}
\renewcommand{\thetable}{C\arabic{table}}

\section*{Appendix B. Learning Algorithm}
\label{app:learning}

\begin{figure}[!ht]
    \centering
    \includegraphics[width=\linewidth]{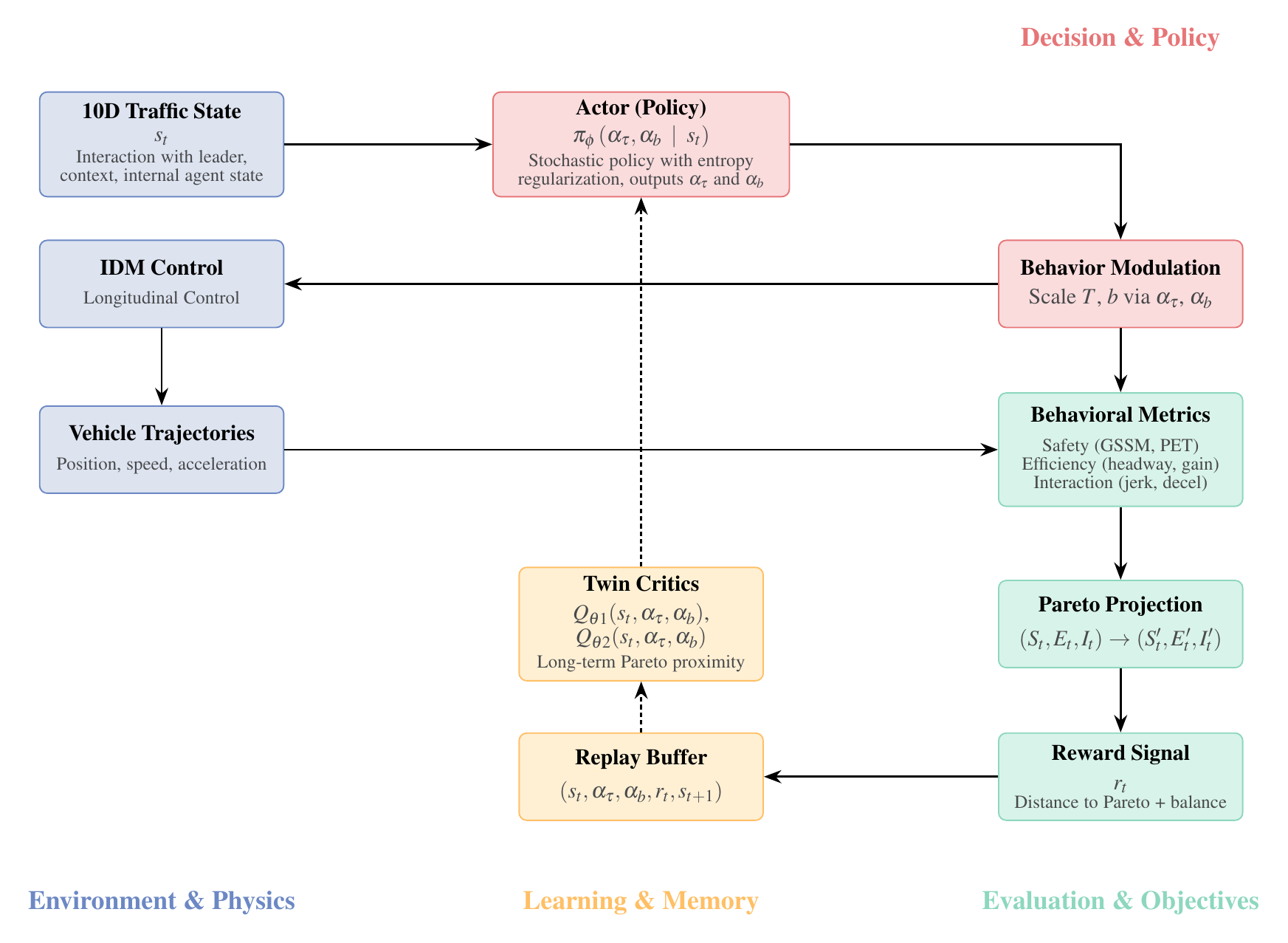}
    \caption{Pareto-guided SAC framework for AV behavior modulation. The actor outputs two modulation factors controlling time headway and comfortable deceleration. Six behavioral metrics are computed at each timestep and mapped to the $(R,F,S)$ objective space through quantile-adapted normalization, with rewards based on proximity to the empirical Pareto frontier.}
    \label{fig:sac_flow}
\end{figure}

The training loop is illustrated in Algorithm~\ref{alg:sac_training} and Figure~\ref{fig:sac_flow}.

\begin{algorithm}[!ht]
\caption{Pareto-Guided SAC Training}
\label{alg:sac_training}
\begin{algorithmic}[1]
\State \textbf{Given:} Empirical Pareto frontier $\mathcal{F}$, baseline simulation ECDFs, adapted thresholds (Table~\ref{tab:qq_thresholds})
\State Initialize actor $\pi_\phi$, twin critics $Q_{\theta_1}$, $Q_{\theta_2}$, and their target copies
\State Initialize entropy coefficient $\lambda$, replay buffer $\leftarrow \varnothing$

\For{each training batch}
    \State Run 16 independent 3600\,s SUMO episodes in parallel
    \For{each episode}
        \State Sample HDV parameters $(T, s_0, a, b)$ from truncated normals (Table~\ref{tab:params})
        \For{each departing AV $i$}
            \State Sample EAB profile: $\eta^k \sim \text{U}(0.5, 1.5)$, $\epsilon^k \sim \text{U}(-0.15, 0.15)$, $t^1 \sim \text{U}(0, 25)$
        \EndFor
        \For{each simulation timestep ($\Delta t = 0.1$\,s)}
            \For{each active AV $i$}
                \State Compute EAB multiplier $\eta_i(t)$ from piecewise profile
                \State Compute six metrics: $M_t$, PET, headway, string stability gain, $|\text{jerk}|$, deceleration
                \State Assemble 10-dimensional state $s_t \in [0,1]^{10}$ \Comment{Eq.~\eqref{eq:state_vector}}
                \State Sample $a_t \sim \pi_\phi(\cdot \mid s_t)$; map to $(\alpha_\tau, \alpha_b) \in [0.3, 2.0]$ \Comment{Eq.~\eqref{eq:action_map}}
                \State Apply exponential smoothing to obtain $\bar{\alpha}_{\tau,t}$ and $\bar{\alpha}_{b,t}$ \Comment{Eq.~\eqref{eq:smoothing}}
                \State Set $T_t \leftarrow 1.55 \cdot \eta_i(t) \cdot \bar{\alpha}_{\tau,t}$, \; $b_t \leftarrow 1.02 \cdot \bar{\alpha}_{b,t}$ \Comment{Eq.~\eqref{eq:control}}
                \State Score each metric via simulation ECDF; compute composites $R_t, F_t, S_t$
                \State Count violated dimensions $n_{\text{violated}}$ using adapted thresholds
                \State Apply co-occurrence penalty to obtain $R_t', F_t', S_t'$ \Comment{Eq.~\eqref{eq:penalty}}
                \State Compute distance $d(\mathbf{x}_t', \mathcal{F})$ to nearest upper facet of the frontier
                \State $r_t \leftarrow -d(\mathbf{x}_t',\, \mathcal{F})^{0.5} + 0.5 \cdot \min(R_t',\, F_t',\, S_t')$ \Comment{Eq.~\eqref{eq:reward}}
                \State Add transition $(s_t, a_t, r_t, s_{t+1})$ to replay buffer
            \EndFor
        \EndFor
    \EndFor
    \State Perform up to 1000 gradient updates, each on a minibatch of 256:
    \For{each update}
        \State Update $Q_{\theta_1}$, $Q_{\theta_2}$ using $\gamma = 0.99$ \Comment{Eq.~\eqref{eq:sac_objective}}
        \State Update $\pi_\phi$ to maximize expected return with entropy bonus
        \State Adjust $\lambda$ toward target entropy $-\dim(\mathcal{A}) = -2$
        \State Blend target copies toward current critics at rate $\tau_{\text{soft}} = 0.005$
    \EndFor
\EndFor
\end{algorithmic}
\end{algorithm}

\clearpage
\appendix
\renewcommand{\thesection}{C}
\setcounter{figure}{0}
\setcounter{table}{0}
\renewcommand{\thefigure}{D\arabic{figure}}
\renewcommand{\thetable}{D\arabic{table}}

\section*{Appendix C. Ablation Studies}
\label{app:ablation}

\subsection{Pareto Set}
\label{app:pareto}

\subsubsection{Spatial and Situational Coverage}
 
\begin{figure}[!ht]
    \centering
    \includegraphics[width=0.65\linewidth]{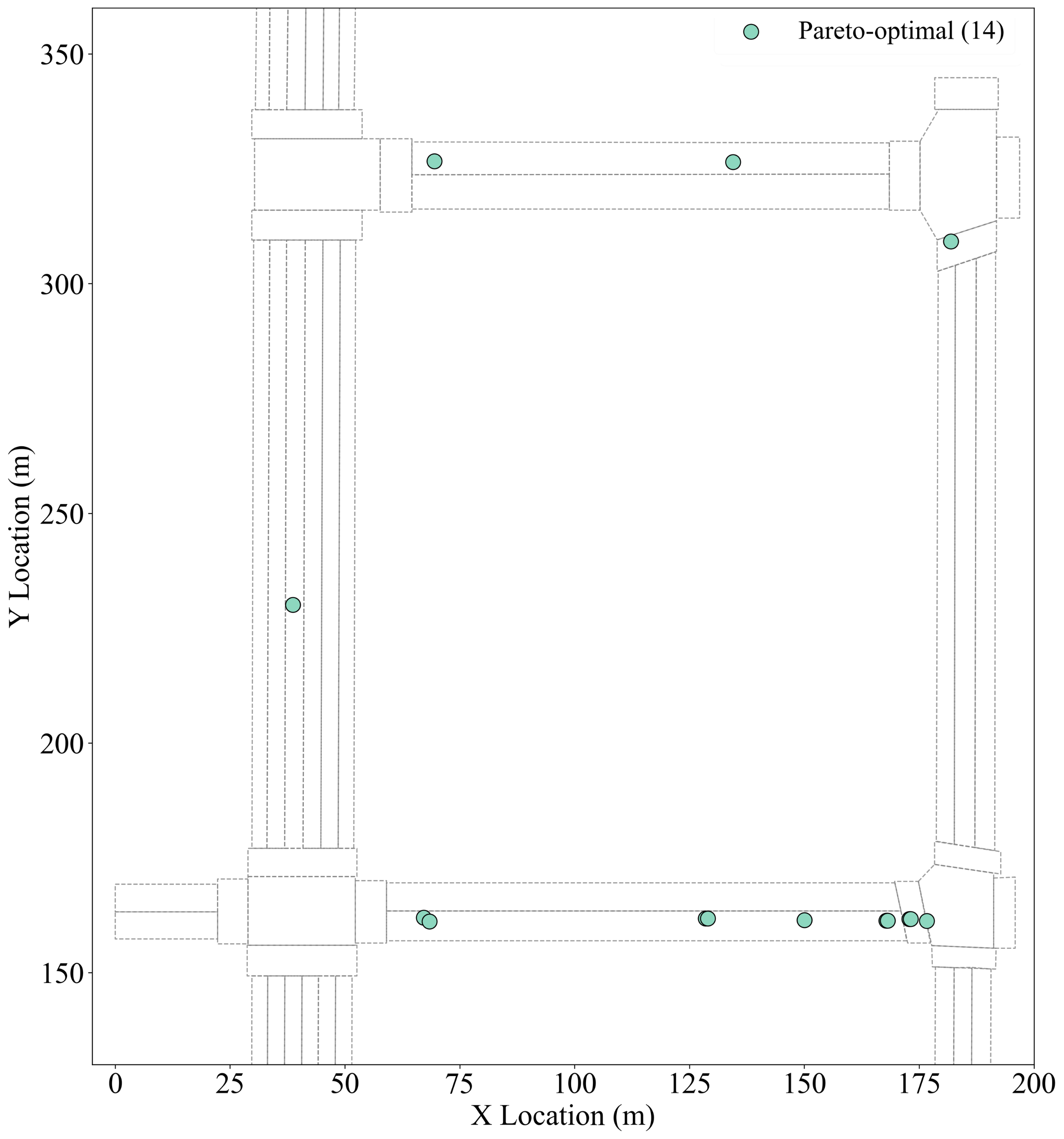}
    \caption{Spatial distribution of the 14 Pareto-optimal observations on the Foggy Bottom road network.}
    \label{fig:pareto_on_site}
\end{figure}

The 14 Pareto-optimal observations originate from six distinct vehicles and are distributed across the Foggy Bottom road network as shown in Figure~\ref{fig:pareto_on_site}. Their spatial distribution spans one-way midblock segments, two-way midblock segments, approaches to signalized intersections, left-turn movements at signalized intersections, approaches to stop-controlled intersections, and traversals through stop-controlled intersections. This diversity confirms that the Pareto surface captures alignment behavior across the range of operational situations present in the network.
 
\subsubsection{Role of the I-395 Dataset in Normalization}
 
Although no I-395 observations reach the Pareto frontier, the freeway dataset plays a critical role in shaping the normalization space that determines frontier membership. Because composite scores are computed through ECDF percentile ranks, every observation in the pooled dataset influences where a given metric value falls on the $[0,1]$ scale. I-395 observations contribute 41.1\% of all scored rows in the ranking pool.
 
An ablation study quantifies this effect by re-running the full pipeline with rank normalization computed on Foggy Bottom observations alone.
 
\medskip
\noindent\textbf{\textit{Score Displacement.}} Because composite scores are percentile ranks, adding or removing observations from the ranking pool shifts the score of every existing observation even when its raw metric values do not change. Table~\ref{tab:score_displacement} reports the per-metric shift for Foggy Bottom observations when I-395 is included. Anderson-Darling tests rejected normality at the 5\% level for all six shift distributions, so significance was assessed with the nonparametric Wilcoxon signed-rank test. All shifts are significant ($p < 10^{-100}$). The largest shift occurs in headway, where I-395 vehicles' shorter following distances push Foggy Bottom scores downward by 0.195 on average, with individual shifts as large as 0.307. In the opposite direction, I-395's higher risk values and shorter PET lift Foggy Bottom risk scores by 0.050 and 0.144, respectively.
 
\begin{table}[!ht]
\centering
\caption{Per-metric score displacement for Foggy Bottom observations when I-395 is included in the ranking pool. Positive shift indicates a higher (better) score under the combined ranking.}
\label{tab:score_displacement}
\begin{tabular}{lrrrl}
\toprule
Metric & Mean shift & Max $|\Delta|$ & Wilcoxon $p$ & Direction \\
\midrule
Maximum risk  & $+0.050$ & 0.084 & $<10^{-300}$ & improved \\
PET           & $+0.144$ & 0.203 & $<10^{-300}$ & improved \\
Headway       & $-0.195$ & 0.307 & $<10^{-300}$ & worsened \\
Gain          & $+0.056$ & 0.153 & $<10^{-300}$ & improved \\
$|$Jerk$|$    & $+0.011$ & 0.066 & $<10^{-100}$ & improved \\
Deceleration  & $-0.036$ & 0.078 & $<10^{-300}$ & worsened \\
\bottomrule
\end{tabular}
\end{table}
 
\begin{figure}[!ht]
    \centering
    \includegraphics[width=\linewidth]{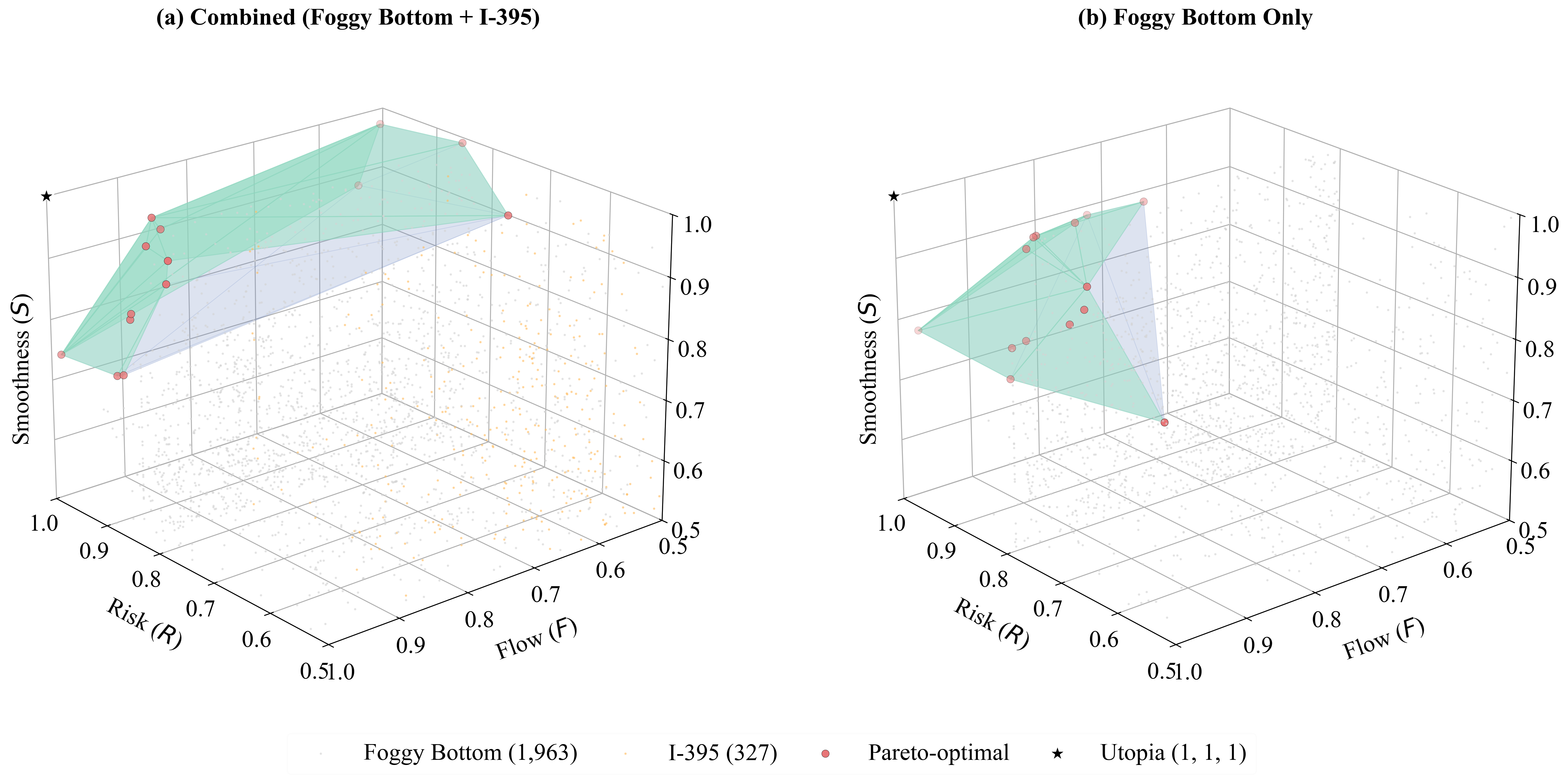}
    \caption{Ablation of I-395's contribution to the Pareto surface. (a)~Combined surface using both datasets in the ranking pool. (b)~FB-only surface using Foggy Bottom observations alone.}
    \label{fig:pareto_ablation}
\end{figure}

\medskip
\noindent\textbf{\textit{Frontier Comparison.}} Re-ranking on Foggy Bottom alone produces a visibly different frontier (Figure~\ref{fig:pareto_ablation}). Both conditions yield 14 vertices, but the shapes they form are notably different. The combined convex hull is more than three times the volume of the Foggy Bottom-only hull (0.0137 vs.\ 0.0039, a 247\% difference) and roughly twice the surface area (0.408 vs.\ 0.193). The hull centroid moves from $(0.865, 0.856, 0.904)$ to $(0.777, 0.944, 0.913)$, creating Euclidean shift of 0.125 driven primarily by risk rising and flow falling. To measure how far apart the two frontiers sit overall, the symmetric Hausdorff distance computes the largest nearest-neighbor gap between their vertices. The result, 0.322, equals 44.9\% of the diagonal of the bounding box enclosing all vertices from both conditions, confirming that the two frontiers occupy distinct regions of the objective space. 
 
\medskip
\noindent\textbf{\textit{I-395 Distributional Profile.}} I-395 observations cluster in the lower region of the $(R,F,S)$ space, with mean scores of $R = 0.246$, $F = 0.363$, $S = 0.280$ compared to $R = 0.537$, $F = 0.446$, $S = 0.456$ for Foggy Bottom. The closest I-395 point to the Pareto surface lies at a distance of 0.033, confirming that the freeway dataset shapes the frontier through score displacement rather than through direct membership.
 
This ablation justifies pooling both facility types into a single normalization space. The framework constructs a general-purpose behavioral alignment surface rather than facility-specific ones and seeks to remain dataset-agnostic. A freeway-only or intersection-only surface would capture local norms but miss the cross-facility calibration that rank normalization provides. This design choice is revisited in Section~\ref{sec:transfer}, where the policy trained against this surface is tested across five distinct facility types.

\subsection{Reward Structure}
\label{app:reward}

\begin{figure}[t]
    \centering
    \includegraphics[width=0.9\textwidth]{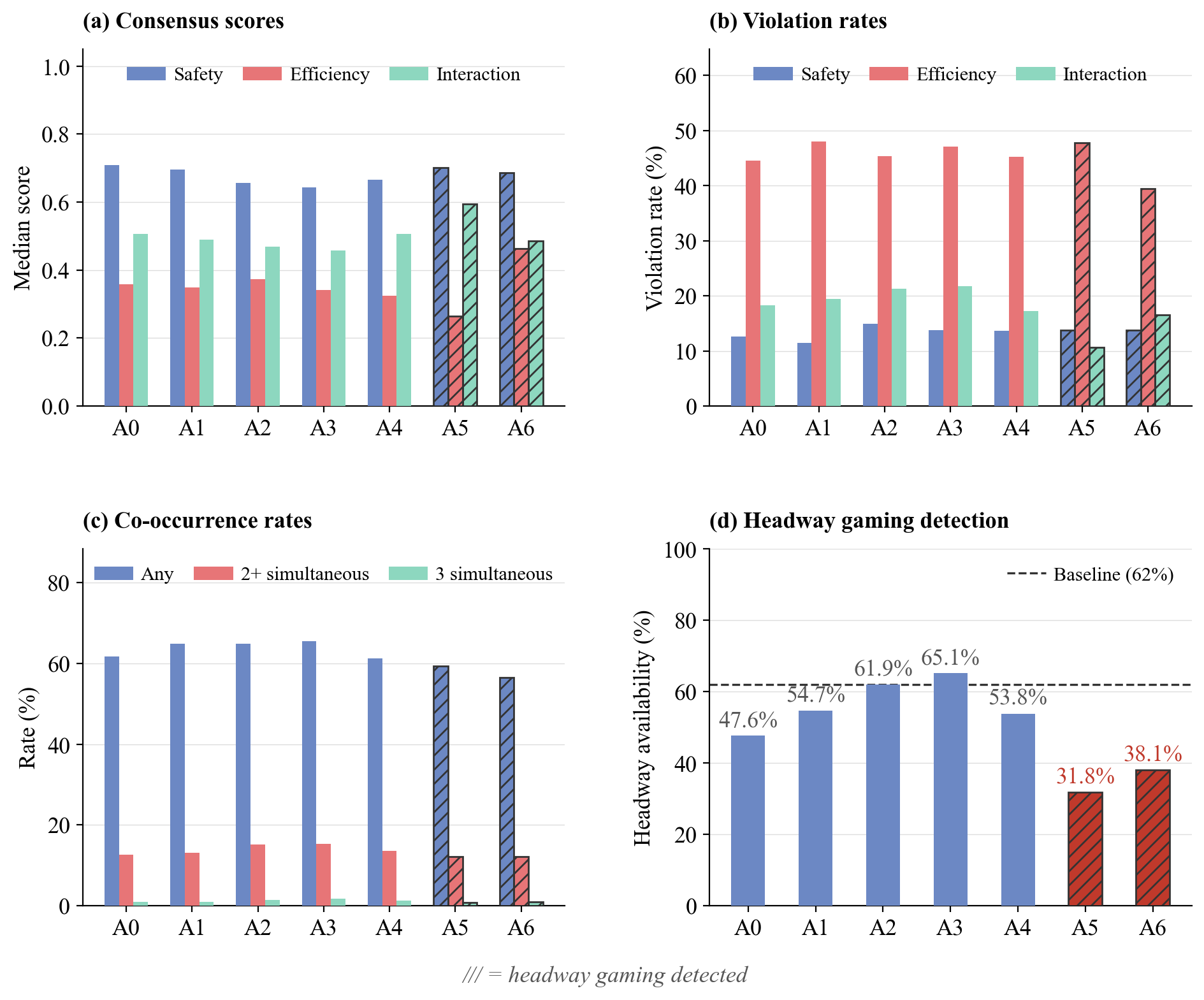}
    \caption{Ablation study results across six reward variants (A1--A6) compared to the adopted configuration A0. Panels (a)--(c) show behavioral alignment scores, violation rates, and co-occurrence rates; hatched bars indicate variants flagged for headway evasion. Panel (d) shows headway availability relative to the 62\% baseline.}
    \label{fig:ablation_panels}
\end{figure}

Six ablation variants (A1--A6) isolate the contribution of each reward design choice relative to the adopted configuration A0, which uses $r_t = -d^{0.5} + 0.5 \cdot \min(R', F', S')$ with a co-occurrence penalty of $0.1 \cdot n_{\text{violated}}^2$. All variants are trained and evaluated on the same network. The results are summarized in Figure~\ref{fig:ablation_panels}.

\textbf{Distance concavity (A1, A2).} Replacing the square-root distance exponent with linear ($d^{1.0}$, A1) or steeper concavity ($d^{0.25}$, A2) degrades all three behavioral alignment scores. A2 raises the risk violation rate from 12.6\% to 14.9\% and pushes 2+ co-occurrence from 12.6\% to 15.1\%, indicating that excessive concavity reduces the gradient signal before the policy reaches the Pareto front.

\textbf{Quality weight (A3, A4).} Removing the quality term ($0.5 \cdot \min(R_t',\, F_t',\, S_t')$) entirely (A3) produces the worst mean per-step reward ($-0.661$) and the lowest scores across all three dimensions. Doubling the quality weight to 1.0 (A4) drops flow to a median of 0.325, the lowest of any variant, while risk and smoothness remain comparable to A0. The adopted weight of 0.5 balances feasibility pressure with quality incentive.

\textbf{Co-occurrence penalty (A5).} Removing the penalty yields the best mean per-step reward ($-0.602$) and the highest smoothness score (0.595). However, headway availability drops to 31.8\%, roughly half the 62\% baseline (Fig.~\ref{fig:ablation_panels}d). The policy avoids car-following situations rather than managing them, inflating its smoothness score on a biased subset of timesteps.

\textbf{Weighted sum (A6).} Replacing the Pareto distance with a flat $\tfrac{1}{3}(R' + F' + S')$ objective also triggers headway metric evasion (38.1\% availability). While A6 achieves the lowest overall violation rate (56.6\%) and the highest flow score (0.463), these gains reflect scenario avoidance rather than improved driving. By maintaining artificially long headways most of the time, the policy reduces risk conflicts and shifts flow scoring toward string stability gain alone. The median headway of 2.195 s, the lowest of any variant when car-following does occur, confirms that the policy oscillates between avoiding car-following entirely and tailgating when it cannot.

A0 is the only variant that maintains the highest risk score (0.709), competitive smoothness (0.506), and headway availability within the expected range, without evidence of metric evasion. The remaining analysis therefore uses A0 exclusively.

\end{document}